\PassOptionsToPackage{table}{xcolor}
\documentclass[sigconf,nonacm]{acmart}

\usepackage{booktabs}
\usepackage{multirow}
\usepackage{makecell}
\usepackage{adjustbox}
\usepackage{array}
\usepackage{pifont}
\usepackage{tikz}
\usepackage{enumitem}
\usepackage{xspace}
\usepackage{tcolorbox}
\usetikzlibrary{arrows.meta,positioning,fit,calc,shadows}
\usetikzlibrary{backgrounds}
\graphicspath{{figures/}}

\definecolor{okgreen}{HTML}{387432}
\definecolor{badred}{HTML}{943227}
\definecolor{actv1}{HTML}{C7D3BF}
\definecolor{actv4}{HTML}{708F60}
\definecolor{rmBlue}{HTML}{DCE6F2}
\definecolor{rmPink}{HTML}{F9DEDC}\definecolor{rmPinkD}{HTML}{B5655E}
\definecolor{rmGray}{HTML}{E9EDF2}\definecolor{rmGrayD}{HTML}{6C7A89}
\definecolor{rmGreen}{HTML}{E2F0D9}\definecolor{rmGreenD}{HTML}{5E8B4A}
\definecolor{rmViolet}{HTML}{ECE4F3}\definecolor{rmVioletD}{HTML}{7D62A0}
\definecolor{rmYellow}{HTML}{FFF2CC}\definecolor{rmYellowD}{HTML}{B08A1E}

\newcommand{\cmark}{\textcolor{okgreen}{\ding{51}}}
\newcommand{\xmark}{\textcolor{badred}{\ding{55}}}
\newcommand{\stActive}{\textcolor{okgreen}{\ding{108}}\,\textsf{active}}
\newcommand{\stInactive}{\textcolor{badred!70}{\ding{109}}\,\textsf{inactive}}
\DeclareRobustCommand*\emptycirc{\tikz[baseline=-0.6ex]\draw (0,0) circle (2.4pt);}
\DeclareRobustCommand*\halfcirc{\tikz[baseline=-0.6ex]{\draw (0,0) circle (2.4pt);\fill (0,0) -- (0,2.4pt) arc[start angle=90,end angle=-90,radius=2.4pt] -- cycle;}}
\DeclareRobustCommand*\fullcirc{\tikz[baseline=-0.6ex]\fill (0,0) circle (2.4pt);}

\newcommand{\SH}{\textsf{SH}\xspace}
\newcommand{\MAL}{\textsf{Mal}\xspace}
\newcommand{\COV}{\textsf{Cov}\xspace}
\newcommand{\F}{\mathbb{F}}
\newcommand{\Fp}{\mathbb{F}_p}
\newcommand{\Ftwo}{\mathbb{F}_2}
\newcommand{\Zl}{\mathbb{Z}_{2^{\ell}}}
\newcommand{\sh}[1]{[\![#1]\!]}
\newcommand{\para}[1]{\smallskip\noindent\textbf{#1}\xspace}
\newcommand{\RQ}[1]{\textbf{RQ#1}}
\newcounter{takeaway}
\tcbuselibrary{breakable}
\newcommand{\takeaway}[2][]{\refstepcounter{takeaway}\par\smallskip\noindent
  \begin{tcolorbox}[colback=rmBlue,colframe=actv4,boxrule=0.4pt,arc=1pt,
    left=3pt,right=3pt,top=2pt,bottom=2pt,#1]\small\textbf{Takeaway~\thetakeaway.}~#2\end{tcolorbox}\par\smallskip}

\begin{document}

\title[SoK: Bridging Secure Multi-Party Computation Protocols and Open-Source Frameworks]{SoK: Bridging Secure Multi-Party Computation Protocols\texorpdfstring{\\}{ }and Open-Source Frameworks}

\author{Fuyi Wang}
\authornote{Equal contribution.}
\affiliation{%
  \institution{RMIT University}
  \city{Melbourne}
  \state{VIC}
  \country{Australia}
}

\author{Yaxi Yang}
\authornotemark[1]
\affiliation{%
  \institution{Nanyang Technological University}
  \city{Singapore}
  \country{Singapore}
}

\author{Junzhe Dong}
\affiliation{%
  \institution{Shanghai Jiao Tong University}
  \city{Shanghai}
  \country{China}
}

\author{Chao Chen}
\affiliation{%
  \institution{RMIT University}
  \city{Melbourne}
  \state{VIC}
  \country{Australia}
}

\author{Leo Yu Zhang}
\affiliation{%
  \institution{Griffith University}
  \city{Gold Coast}
  \state{QLD}
  \country{Australia}
}

\author{Ming Ding}
\affiliation{%
  \institution{Data61, CSIRO}
  \city{Sydney}
  \state{NSW}
  \country{Australia}
}

\author{Kok-Leong Ong}
\affiliation{%
  \institution{RMIT University}
  \city{Melbourne}
  \state{VIC}
  \country{Australia}
}

\author{Jianying Zhou}
\affiliation{%
  \institution{Singapore University of Technology and Design}
  \city{Singapore}
  \country{Singapore}
}

\renewcommand{\shortauthors}{Wang et al.}

\begin{abstract}
Secure multi-party computation (MPC) has progressed from feasibility results to protocols that evaluate billions of gates per second, and dozens of open-source frameworks now promise to make these protocols usable. Yet the bridge between protocol research and frameworks is poorly understood: protocol families are described under incompatible assumptions, frameworks often implement only part of what their papers describe or rely on a trusted dealer that is easy to overlook, published performance figures are rarely comparable, and new protocols seldom reach maintained code bases.
This SoK systematizes that bridge for general-purpose MPC built from secret sharing, oblivious transfer, and garbled circuits. First, we organize modern protocol families (i.e., honest-majority Shamir and replicated sharing, the SPDZ family and TinyOT-style Boolean protocols, two- and multi-party garbling, and dealer-assisted function secret sharing) along explicit criteria: corruption threshold, adversary, algebraic domain, source of preprocessing, online cost, and limitations. Second, we map these families onto 33 open-source frameworks, validating every entry against source code and documentation and separating implemented from claimed guarantees. Third, under one harness and an emulated LAN/WAN, we benchmark 21 protocols inside one code base and nine frameworks on the same protocol classes. This separates protocol effects (e.g., malicious security costs 2.7--12$\times$ with an honest majority but 34--112$\times$ for dishonest-majority secret sharing) from implementation and configuration effects (up to 16$\times$ within one protocol class), and it surfaced correctness defects in three frameworks. Finally, we trace how protocols do (and do not) flow into maintained frameworks and derive a prioritized list of open problems.
\end{abstract}



\maketitle

\section{Introduction}
\label{sec:intro}

Secure multi-party computation (MPC) allows $n$ mutually distrusting parties to jointly evaluate a function on private inputs while revealing nothing beyond the output~\cite{yao1986generate,goldreich1987play,benor1988completeness}. Four decades of research have made MPC concretely efficient: honest-majority three-party protocols evaluate over a billion Boolean gates per second~\cite{araki2017optimized}; the SPDZ family provides active security against a dishonest majority with a fast information-theoretic online phase~\cite{damgaard2012multiparty,keller2016mascot,keller2018overdrive,cramer2018spdz2k}; and garbling and oblivious-transfer (OT) techniques have been driven close to known lower bounds~\cite{zahur2015two,rosulek2021three,boyle2019efficient}. 
MPC now underpins privacy-preserving machine learning (PPML), private set intersection (PSI), and secure analytics. Dozens of open-source frameworks aim to put these protocols in the hands of developers. They range from general-purpose compilers such as MP-SPDZ~\cite{keller2020mp} to ML-oriented systems such as CrypTen~\cite{knott2021crypten} and SecretFlow~\cite{ma2023secretflow}.

Using these frameworks correctly, however, requires knowledge that is scattered across protocol papers, repositories, and benchmark sections. We identify three recurring gaps.
\textbf{(G1) Assumption gap:} Frameworks are routinely compared even though they target different corruption thresholds and adversaries, and several obtain their preprocessing from a trusted dealer. An assumption that disappears from view when only online costs are reported.
\textbf{(G2) Implementation gap:} The guarantees described in a framework's paper and those implemented in its public repository can differ, and many repositories are no longer maintained.
\textbf{(G3) Transfer gap:} Protocol advances are usually released as stand-alone prototypes, so practitioners cannot readily use them and researchers repeatedly re-implement baselines.
The only prior systematization of general-purpose MPC frameworks, by Hastings et al.~\cite{hastings2019sok}, assessed the usability of eleven general-purpose compilers in 2019. Since then, new protocol families (silent preprocessing, four-party honest-majority protocols, function-dependent preprocessing, dealer-assisted function secret sharing) and a generation of ML-oriented frameworks have appeared, while several earlier frameworks have been archived.

We focus on general-purpose MPC built from secret sharing (SS), OT, and garbled circuits (GC), and on the frameworks that implement it. Homomorphic encryption (HE) appears only where it serves as a subroutine, e.g., to generate preprocessing material; FHE schemes and libraries have dedicated surveys~\cite{marcolla2022survey}, as do outsourced computation~\cite{shan2018practical}, multi-party PSI~\cite{vos2024sok}, share conversions for PPML~\cite{zbudila2025sok}, and cryptographic neural-network computation~\cite{ng2023sok}. Applications enter our analysis only as {consumers} of frameworks. We ask four research questions:
\begin{itemize}%
  \item[\RQ{1}] Which protocol families underlie today's frameworks, and which assumptions (corruption threshold, adversary, trusted setup) and costs do they entail?
  \item[\RQ{2}] Which families does each framework actually implement, and where do implemented and claimed guarantees differ?
  \item[\RQ{3}] How do protocols and their implementations perform on basic operations within the same security setting, and what do measured costs reveal about their bottlenecks?
  \item[\RQ{4}] To what extent do research protocols build on, and feed back into, maintained frameworks?
\end{itemize}

Guided by these four research questions, this SoK makes the following contributions:
\begin{itemize}[leftmargin=*,topsep=1pt,itemsep=1pt]
  \item A systematization of eight protocol families, spanning honest-majority (Shamir, three-party replicated, and four-party), dishonest-majority (the SPDZ family and GMW/TinyOT-style Boolean protocols), garbling (two-party Yao and multiparty BMR), and dealer-assisted FSS protocols. We compare them along explicitly defined criteria, trace function-dependent preprocessing to its origins, and identify their limitations (\S\ref{sec:protocols}).
  \item A validated map of 33 frameworks onto these families that distinguishes implemented from claimed security and exposes reliance on trusted dealers (\S\ref{sec:frameworks}).
  \item A reproducible benchmark under one harness and an emulated network: 21 protocol variants inside one code base, nine frameworks on matching protocol classes, and ML workloads and party scaling. It separates protocol from implementation effects, shows that the accounting of preprocessing and its trust source reorders the options, and comes with a full configuration record and the code defects it uncovered (\S\ref{sec:benchmark}).
  \item An analysis of how protocols reach frameworks, and a prioritized list of open problems (\S\ref{sec:transfer}, \S\ref{sec:open}).
\end{itemize}

\para{Relation to prior surveys.} Table~\ref{tab:surveys} positions this SoK. Textbooks and protocol surveys~\cite{evans2018pragmatic,orsini2020efficient,feng2022concretely,lindell2020secure} explain protocols but do not examine implementations; application-centric SoKs~\cite{ng2023sok,vos2024sok,zbudila2025sok,zhou2024secure} cover one domain; Hastings et al.~\cite{hastings2019sok} study compiler usability but deliberately avoid performance comparisons, and Haralampieva et al.~\cite{haralampieva2020systematic} benchmark encrypted-ML frameworks on applications without fixing trust models. Our distinct contribution is the explicit link between protocol families, the code that implements them, and the conditions under which their measured performance is comparable.

\begin{table}[t]
\centering
\caption{Positioning against prior surveys and SoKs. \textbf{Fam.}: systematizes general MPC protocol families; \textbf{Fw.}: systematically compares multiple frameworks; \textbf{Val.}: checks framework claims against source code; \textbf{Bench.}: new measurements of several frameworks on one testbed. \fullcirc~yes, \halfcirc~partially/discussed, \emptycirc~no.}
\label{tab:surveys}
\vspace{-3mm}
\small
\begin{adjustbox}{width=\columnwidth}
\begin{tabular}{@{}llcccc@{}}
\toprule
\textbf{Work} & \textbf{Focus} & \textbf{Fam.} & \textbf{Fw.} & \textbf{Val.} & \textbf{Bench.}\\
\midrule
Shan et al.~\cite{shan2018practical} & Outsourced computation & \halfcirc & \emptycirc & \emptycirc & \emptycirc\\
Evans et al.~\cite{evans2018pragmatic} & MPC protocols (textbook) & \fullcirc & \halfcirc & \emptycirc & \emptycirc\\
Hastings et al.~\cite{hastings2019sok} & General-purpose compilers & \halfcirc & \fullcirc & \fullcirc & \emptycirc\\
Orsini~\cite{orsini2020efficient} & Dishonest-majority active MPC & \fullcirc & \emptycirc & \emptycirc & \emptycirc\\
Lindell~\cite{lindell2020secure} & MPC overview & \halfcirc & \halfcirc & \emptycirc & \emptycirc\\
Feng and Yang~\cite{feng2022concretely} & Concretely efficient MPC & \fullcirc & \halfcirc & \emptycirc & \emptycirc\\
Marcolla et al.~\cite{marcolla2022survey} & Fully homomorphic encryption & \emptycirc & \halfcirc & \emptycirc & \emptycirc\\
Ng and Chow~\cite{ng2023sok} & Neural-network computation & \halfcirc & \halfcirc & \emptycirc & \emptycirc\\
Vos et al.~\cite{vos2024sok} & Multi-party PSI & \emptycirc & \emptycirc & \emptycirc & \emptycirc\\
Zhou et al.~\cite{zhou2024secure} & MPC for ML & \halfcirc & \halfcirc & \emptycirc & \emptycirc\\
Zbudila et al.~\cite{zbudila2025sok} & SS protocols \& conversions (PPML) & \fullcirc & \halfcirc & \emptycirc & \emptycirc\\
Haralampieva et al.~\cite{haralampieva2020systematic} & Encrypted-ML benchmark & \emptycirc & \halfcirc & \emptycirc & \fullcirc\\ \hline
\textbf{This SoK} & Protocol--framework bridge & \fullcirc & \fullcirc & \fullcirc & \fullcirc\\
\bottomrule
\end{tabular}
\end{adjustbox}
\vspace{-3mm}
\end{table}

\section{Methodology}
\label{sec:method}

\para{Protocol corpus.} Our protocol corpus is curated, not the result of an exhaustive literature search. It grew from textbooks and surveys~\cite{evans2018pragmatic,orsini2020efficient,hastings2019sok} and the works they cite, and covers, for each family of Table~\ref{tab:families}, the works that introduced the family or its core technique and representative works that changed its online or preprocessing cost, round complexity, corruption threshold, or adversary model. A work is included only if it is peer-reviewed and targets general arithmetic or Boolean computation, or the preprocessing such protocols consume; protocols for a single functionality (e.g., PSI) and FHE-only computation are excluded. The corpus comprises the 65 works cited in \S\ref{sec:protocols} (1986--2026); \S\ref{sec:transfer} traces the 43 implementable protocols of Table~\ref{tab:families} into code.

\para{Framework selection.} Candidates are the union of the compilers studied by Hastings et al.~\cite{hastings2019sok}, the code bases named in the implementation sections of the protocol corpus, and a GitHub search for MPC-related topics. A framework is included if (I1) its source code is public; (I2) it implements at least one SS-, OT-, or GC-based protocol for general functions or a general tensor API, or provides the OT/VOLE/garbling building blocks on which such protocols are built; and (I3) it has a peer-reviewed description or at least 100 GitHub stars. We exclude HE-only libraries (e.g., SEAL, HElib, OpenFHE, Lattigo, Concrete), utility libraries (e.g., ENCRYPTO\_utils), and GitHub {organizations}: we name concrete libraries (e.g., libOTe rather than the osu-crypto organization). 33 frameworks satisfy I1--I3. Compilers that only emit programs for another framework's protocols (HyCC, Viaduct, CirC) fail I2, and MOTION2NX, a MOTION fork described only in a non-archival workshop abstract and with fewer than 100 stars, fails I3.

\para{Data extraction and validation.} For each framework we recorded the implemented protocol families, number of parties, corruption threshold, adversary model, algebraic domains, and source of preprocessing. Sources were consulted in the order source code $\to$ official documentation $\to$ framework paper; when code and paper disagree we record the implemented guarantee and mark the claimed one. All categorical entries, licenses, maintenance status, and star counts were validated against the repositories in 11/2026.

\para{Comparison criteria.} We do not aggregate attributes into scores or radar charts: such scores hide the fact that, e.g., security notions are not totally ordered. Every column of Tables~\ref{tab:families} and~\ref{tab:frameworks} is a categorical or asymptotic attribute defined in its caption. Qualitative repository attributes (documentation, examples) follow the rubric in \S\ref{sec:frameworks}.

\section{Background}
\label{sec:background}

\para{Parties and adversaries.} Parties $P_1,\dots,P_n$ hold inputs $x_1,\dots,x_n$ and evaluate $f$ represented as an arithmetic or Boolean circuit. An adversary corrupts up to $t$ parties: \emph{honest majority} means $t<n/2$, \emph{dishonest majority} $t\le n-1$. A \emph{semi-honest} (\SH) adversary follows the protocol but inspects its view; a \emph{malicious} (\MAL) adversary deviates arbitrarily; a \emph{covert} (\COV) adversary deviates but is caught with probability at least a deterrence factor $\epsilon$~\cite{aumann2010covert}. Security is defined by simulation~\cite{lindell2017simulate}: whatever the adversary achieves in the real execution it could also achieve in an ideal world with a trusted party computing $f$; universal composability (UC) additionally guarantees security under concurrent composition~\cite{canetti2001universally}.

\begin{figure}[t]
\centering
\includegraphics[width=0.74\columnwidth]{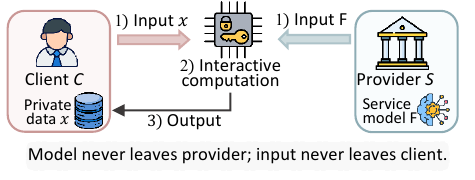}\\[-0.5mm]{\footnotesize (a) Client--server}\\[1.5mm]
\includegraphics[width=0.75\columnwidth]{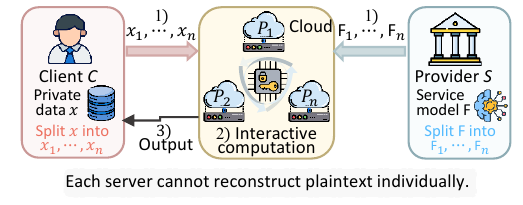}\\[-0.5mm]{\footnotesize (b) Outsourced to $n$ servers}\\[1.5mm]
\includegraphics[width=0.57\columnwidth]{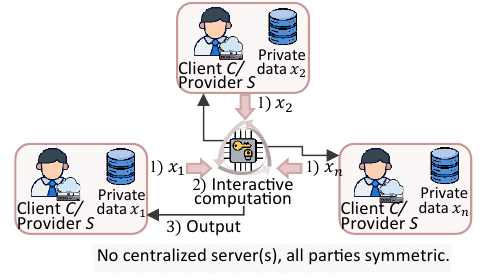}\\[-0.5mm]{\footnotesize (c) Peer-to-peer}
\vspace{-3mm}
\caption{Deployment architectures for MPC. (a) A client and a provider run a two-party protocol directly; the model never leaves the provider and the input never leaves the client. (b) Data owners secret-share inputs and models to $n$ non-colluding servers, which run the protocol; the corruption threshold applies to the servers. (c) Every party contributes input and computes.}
\label{fig:arch}
\vspace{-3mm}
\end{figure}

\para{Deployment models.} MPC is deployed in three architectures (Fig.~\ref{fig:arch}): \ding{182}\emph{client--server}, where e.g.\ a model owner and a data owner run a two-party protocol; \ding{183}\emph{outsourced}, where data owners secret-share their inputs to $n$ non-colluding servers~\cite{wang2022towards}, as in most three- and four-party frameworks and the dealer-assisted ``2+1'' configurations, so that $n$ and $t$ refer to the servers; and \ding{184}\emph{peer-to-peer}, where every party contributes input and computes. The architecture fixes $n$ and $t$, and with them the families of \S\ref{sec:protocols} that apply.

\para{Output guarantees.} Under \emph{security with abort}, a malicious adversary may learn the output and then prevent honest parties from receiving it; \emph{fairness} requires that either all or no parties obtain the output; \emph{guaranteed output delivery} (GOD) requires that honest parties always obtain it. Fairness is impossible in general without an honest majority---already for two-party coin tossing~\cite{cleve1986limits}---so dishonest-majority frameworks provide security with abort, whereas honest-majority (in particular four-party) protocols can provide fairness or GOD.

\para{Algebraic domains.} A prime field $\Fp$ has multiplicative inverses for all nonzero elements. This enables polynomial (Shamir) sharing, and it makes linear MACs secure with forgery probability $1/p$ (below). The ring $\Zl$ matches machine words, so reductions are free and fixed-point arithmetic, truncation, and bit decomposition are cheaper; but even elements have no inverse. Hence Shamir sharing does not apply directly (Galois-ring extensions recover it at a cost~\cite{abspoel2019galois}), and a linear MAC over $\Zl$ can be forged by errors that the key annihilates. SPDZ$_{2^k}$ therefore computes MACs over $\mathbb{Z}_{2^{k+s}}$ to achieve forgery probability about $2^{-s+\log(s+1)}$~\cite{cramer2018spdz2k}. Boolean circuits work over $\Ftwo$; mixed protocols convert between domains~\cite{demmler2015aby,mohassel2018aby3,rotaru2019marbled,escudero2020improved}.

\para{Secret-sharing schemes.} We write $\sh{x}$ for a sharing of $x$.
\ding{182}\emph{Additive} ($n$-out-of-$n$) sharing sets $x=\sum_i x_i$; linear operations are local, and a product uses a Beaver triple $(\sh{a},\sh{b},\sh{c=ab})$: parties open $d=x-a$ and $e=y-b$ and compute $\sh{z}=\sh{c}+d\sh{b}+e\sh{a}+de$~\cite{beaver1992efficient}.
\ding{183}\emph{Shamir} ($(t{+}1)$-out-of-$n$) sharing evaluates a random degree-$t$ polynomial over $\Fp$; a local product has degree $2t$ and must be reduced by resharing, which requires $t<n/2$~\cite{shamir1979share,benor1988completeness}.
\ding{184}\emph{Replicated} sharing (RSS) writes $x$ as a sum of one summand per maximal unqualified set $T$ and gives each party all summands $x_T$ with $P_i\notin T$, i.e., $\binom{n-1}{t}$ summands per party~\cite{ito1989secret}. Products of RSS shares can be computed locally into an additive sharing and then reshared. The exponential share count limits RSS to small $n$: three parties ($t=1$)~\cite{araki2016high,furukawa2017high} and four parties~\cite{gordon2018secure,chaudhari2019trident,dalskov2021fantastic,koti2021tetrad} are the common settings, and replicated sharing over rings has been implemented and evaluated for up to seven parties~\cite{baccarini2023multi}, with $n$-party honest-majority protocols built on it~\cite{koti2023mpclan}.
\ding{185}\emph{Masked} sharing, used with {function-dependent preprocessing}, represents a wire value as $(m_x=x+\lambda_x,\sh{\lambda_x})$ with a public masked value $m_x$ and a shared random mask $\lambda_x$ chosen per wire before inputs are known (\S\ref{sec:fdp}).
\ding{186}\emph{Function secret sharing} (FSS) splits a function $g$ into keys $k_0,k_1$ with $g(x)=g_{k_0}(x)+g_{k_1}(x)$; distributed point and comparison functions enable one-round equality and comparison on masked inputs~\cite{boyle2015function,boyle2021function}.

\para{Oblivious transfer and garbling.} In 1-out-of-2 OT, a receiver with bit $b$ learns $m_b$ of a sender's $(m_0,m_1)$ and nothing else, and the sender learns nothing about $b$. OT extension turns $\lambda$ public-key base OTs into many OTs using symmetric cryptography~\cite{ishai2003extending,roy2022softspoken}; silent OT and VOLE use pseudorandom correlation generators (PCGs) to produce correlations with communication sublinear in their number~\cite{boyle2019efficient,yang2020ferret,couteau2021silver,raghuraman2023expand}. GMW evaluates Boolean circuits on XOR shares; each AND gate costs one 1-out-of-4 OT in the original protocol~\cite{goldreich1987play}, or one OT-generated multiplication triple~\cite{beaver1992efficient}, and the number of rounds grows with the circuit depth. Yao's garbled circuits evaluate any Boolean circuit in a constant number of rounds~\cite{yao1986generate}; free-XOR~\cite{kolesnikov2008improved}, half-gates (two $\lambda$-bit ciphertexts per AND)~\cite{zahur2015two}, and three-halves ($1.5\lambda$ bits per AND)~\cite{rosulek2021three} reduce communication, and fixed-key AES makes garbling fast~\cite{bellare2013efficient}. BMR extends garbling to $n$ parties~\cite{beaver1990round}.

\para{Preprocessing.} Most efficient protocols split into an input-independent \emph{offline} phase that produces correlated randomness (Beaver triples, authenticated triples, random bits, masks) and an \emph{online} phase that consumes it. Preprocessing comes from (i) a \emph{trusted dealer}, (ii) OT extension, (iii) (somewhat) homomorphic encryption, (iv) PCGs, or (v) information-theoretic generation by the computing parties under an honest majority, e.g., double sharings~\cite{damgaard2007scalable} or pseudorandom secret sharing (PRSS) from pre-shared keys~\cite{cramer2005share}. Their trust assumptions differ fundamentally: (i) introduces an additional party that must be trusted not to collude; (ii)--(iv) are run by the computing parties under computational assumptions and tolerate a dishonest majority; and (v) requires an honest majority.

\para{Tools for active security.}
\ding{182}\emph{Information-theoretic MACs.} A one-time MAC with key $k$ is $\varepsilon$-secure if every, even unbounded, adversary that sees one pair $(x,\mathsf{Tag}_k(x))$ outputs a forgery $(x'\neq x,\sigma')$ that verifies with probability at most $\varepsilon$. Over a field, $\mathsf{Tag}_{\alpha,\beta}(x)=\alpha x+\beta$ with uniform $(\alpha,\beta)$ achieves $\varepsilon=1/|\F|$. Pairwise MACs of this form, $M=K+\Delta x$ with a fixed $\Delta$ per verifier and a fresh $K$ per value, authenticate bits in TinyOT and authenticated garbling~\cite{nielsen2012tinyot,wang2017authenticated}. SPDZ instead uses one global key $\alpha$ that is itself secret-shared and stores every value as $(\sh{x},\sh{\alpha x})$. The tag $\alpha x$ is never revealed, so $\alpha$ stays hidden although no additive term is used. To verify an opened value $x'$, each party commits to $\sigma_i=\gamma_i-\alpha_i x'$ (where $\gamma_i$ is its share of $\alpha x$), all commitments are opened, and the parties check $\sum_i\sigma_i=0$. An adversary that shifts $x$ by $\delta\neq 0$ must shift the shared tag by exactly $\alpha\delta$ without knowing $\alpha$, which succeeds with probability $1/|\F|$, or about $2^{-s+\log(s+1)}$ for SPDZ$_{2^k}$. Both guarantees are {statistical}, not perfect; a field of at least $2^{s}$ elements yields $s$-bit statistical security.
\ding{183}\emph{Commitments and coin tossing.} Commitments are hiding and binding; with several parties they must also be non-malleable (or extractable), since otherwise a rushing adversary can copy an honest party's commitment and cancel its contribution. In commit-then-open coin tossing, each party commits to a random seed $s_i$, all commitments are then opened, and the output is $\mathsf{PRG}(\bigoplus_i s_i)$. With such commitments the protocol realizes coin tossing {with abort}: a rushing adversary sees the honest openings before deciding whether to open its own, so honest parties obtain either a uniformly random value or $\bot$, and the output conditioned on no abort can be biased. Restarting after an abort lets the adversary bias the result further; with a dishonest majority, fair coin tossing with negligible bias is impossible in general~\cite{cleve1986limits}. With an honest majority, verifiable secret sharing yields coin tossing with GOD~\cite{feldman1987practical,benor1988completeness}.
\ding{184}\emph{Zero-knowledge proofs} enforce well-formedness, e.g., proofs of plaintext knowledge for HE ciphertexts in SPDZ preprocessing~\cite{damgaard2012multiparty,baum2019topgear}, or distributed proofs on secret-shared data that check multiplications in honest-majority protocols~\cite{boneh2019zero}. Garbling-specific techniques (cut-and-choose, dual execution, authenticated garbling) are discussed with GC2 (\S\ref{sec:gc}).

\section{Protocol Families}
\label{sec:protocols}

Table~\ref{tab:families} organizes the protocols underlying today's frameworks into eight families, first by the corruption model they require and then by their computational paradigm. We describe each family by what it assumes, what it costs, and where it breaks down. Section~\ref{sec:fdp} then discusses function-dependent preprocessing, a technique that cuts across families.

\begin{table*}[t]
\centering
\caption{Systematization of protocol families. \textbf{$n$, $t$}: parties and tolerated corruptions. \textbf{Adv.}: adversary models with practical instantiations (\SH semi-honest, \COV covert, \MAL malicious; ``abort''/``GOD'' = output guarantee). \textbf{Prep.}: where correlated randomness comes from; \emph{FD} = function-dependent. \textbf{Online comm.}: communication per multiplication (arithmetic) or AND gate (Boolean), per party, amortized, for the \SH variant unless stated ($\lambda$: computational security parameter, $\ell$: bit length). \textbf{Rounds}: online rounds as a function of multiplicative depth $d$. \textbf{Implemented in}: implement at least one protocol of the family.}
\label{tab:families}
\vspace{-3mm}
\footnotesize
\setlength{\tabcolsep}{3pt}
\begin{adjustbox}{width=\textwidth}
\begin{tabular}{@{}l p{3.5cm} l l l p{2.5cm} p{1.8cm} l p{2.6cm} p{3.3cm}@{}}
\toprule
\textbf{ID} & \textbf{Family / representative protocols} & \textbf{$n$, $t$} & \textbf{Adv.} & \textbf{Domain} & \textbf{Prep.} & \textbf{Online comm.} & \textbf{Rounds} & \textbf{Main limitation} & \textbf{Implemented in}\\
\midrule
HM1 & Shamir/BGW~\cite{benor1988completeness}; malicious with small overhead~\cite{chida2018fast} & $n\ge3$, $t<\frac{n}{2}$ & \SH, \MAL-abort & $\Fp$ & none, or random double sharings & $O(n)$ elements; $O(1)$ amortized with double sharings~\cite{damgaard2007scalable} & $O(d)$ & field only; $\ge3$ non-colluding servers & MP-SPDZ, SCALE-MAMBA, MPyC, PICCO, JIFF, HoneyBadgerMPC, FairplayMP$^\star$\\
HM2 & Three-party RSS~\cite{araki2016high,furukawa2017high,araki2017optimized}; mixed-mode ABY3~\cite{mohassel2018aby3}; FD masking (ASTRA, Trio)~\cite{chaudhari2019astra,harthkitzerow2025trio}; ML-specific~\cite{wagh2019securenn,wagh2021falcon}; RSS for $n\le7$~\cite{baccarini2023multi} & $n=3$ ($\le7$), $t<\frac{n}{2}$ & \SH, \MAL-abort & $\Zl$, $\Ftwo$ & none (\SH); triples verified by sacrifice (\MAL); FD masks & 1 element ($n=3$) & $O(d)$ & share count $\binom{n-1}{t}$; fixed non-colluding servers & 16 frameworks, e.g., MP-SPDZ, HPMPC, ABY3, SecretFlow-SPU, TF Encrypted, CrypTen\\
HM3 & Four-party RSS and masked evaluation~\cite{gordon2018secure,chaudhari2019trident,byali2019flash,koti2021swift,dalskov2021fantastic,koti2021tetrad} & $n=4$, $t=1$ & \MAL-abort/fair/GOD & $\Zl$, $\Ftwo$ & none or FD masks & $O(1)$ elements & $O(d)$ & four non-colluding servers; batched checks must be joint~\cite{bruggemann2026trying} & MP-SPDZ, HPMPC, Piranha\\
\midrule
DM1 & Additive SS with dealer-free preprocessing: \SH (OT/HE triples)~\cite{demmler2015aby,rathee2020cryptflow2,huang2022cheetah}; SPDZ family: SPDZ~\cite{damgaard2012multiparty}, covert SPDZ~\cite{damgaard2013practical}, MASCOT~\cite{keller2016mascot}, Overdrive~\cite{keller2018overdrive}, TopGear~\cite{baum2019topgear}, SPDZ$_{2^k}$~\cite{cramer2018spdz2k}, Le Mans~\cite{rachuri2022lemans} & $n\ge2$, $t\le n-1$ & \SH, \COV, \MAL-abort & $\Fp$, $\Zl$ & OT ext.\ (ABY, MASCOT, SPDZ$_{2^k}$); SHE+ZK (SPDZ, Overdrive, TopGear); PCG (Le Mans) & 2 elements broadcast; \MAL: + MAC check & $O(d)$ & offline dominates cost; one triple per multiplication; abort only & MP-SPDZ, SCALE-MAMBA, FRESCO, SPDZ-2, ABY, MOTION, EzPC, SecretFlow-SPU\\
DM2 & Boolean SS: GMW~\cite{goldreich1987play}; TinyOT~\cite{nielsen2012tinyot}, MiniMAC~\cite{damgaard2013minimac}, TinyTable~\cite{damgaard2017tinytable} & $n\ge2$, $t\le n-1$ & \SH, \MAL-abort & $\Ftwo$ & OT ext.\ (authenticated bits for \MAL); FD tables & 2 bits broadcast & $O(d)$ & latency-bound for deep circuits; pairwise OT preprocessing & ABY, MOTION, MP-SPDZ, FRESCO\\
\midrule
GC2 & Two-party garbling~\cite{yao1986generate,zahur2015two,rosulek2021three}; \MAL via cut-and-choose~\cite{lindell2007efficient,lindell2016fast}, dual execution~\cite{mohassel2006efficiency,huang2012quid}, authenticated garbling~\cite{wang2017authenticated,katz2018optimizing} & $n=2$, $t=1$ & \SH, \MAL-abort & $\Ftwo$ & base OTs + OT ext.; FD authenticated triples (AG) & $1.5\lambda$--$2\lambda$ bits (garbler) & $O(1)$ & bytes $\propto$ circuit size; $O(\ell^2)$ ANDs per multiplication & EMP-toolkit, Swanky, mpz, Obliv-C, ObliVM, TinyGarble, ABY, MOTION, MP-SPDZ, TASTY\\
GCn & Multi-party garbling: BMR~\cite{beaver1990round}; via SPDZ~\cite{lindell2015efficient}, \SH-optimized~\cite{ben2016optimizing}, OT-based~\cite{hazay2017lowcost}, authenticated~\cite{wang2017global} & $n\ge3$, $t\le n-1$ & \SH, \MAL-abort & $\Ftwo$ & FD distributed garbling & $O(n\lambda)$ bits & $O(1)$ & garbled tables grow with $n$; heavy offline & MP-SPDZ, EMP-toolkit, SCALE-MAMBA, MOTION, FairplayMP\\
\midrule
DA & Dealer-assisted 2PC: dealer-generated Beaver triples~\cite{knott2021crypten}; FSS-based~\cite{boyle2015function,boyle2021function,ryffel2022ariann,jawalkar2024orca} & $n=2$ + dealer & \SH & $\Zl$ & trusted dealer (FD keys for FSS) & 2 elements; $O(\ell)$ bits per comparison (FSS) & \begin{tabular}[l]{@{}l@{}}$O(d)$;\\ $O(1)$ per FSS gate\end{tabular} & dealer must not collude; FSS key size & MP-SPDZ, JIFF, CrypTen, TF Encrypted, SecretFlow-SPU, EzPC, PySyft\\
\bottomrule
\end{tabular}
\end{adjustbox}
\begin{flushleft}\scriptsize
$^\star$FairplayMP uses BGW-style sharing to generate a BMR garbled circuit.
\end{flushleft}
\vspace{-4mm}
\end{table*}

\subsection{Honest-Majority Families}
\label{sec:hm}

\para{HM1: Shamir sharing.} BGW evaluates arithmetic circuits over $\Fp$ with perfect security against $t<n/2$ semi-honest or $t<n/3$ malicious parties~\cite{benor1988completeness}. Each multiplication requires a degree reduction in which every party reshares its local product. Malicious security with abort for $t<n/2$ costs roughly twice the semi-honest protocol~\cite{chida2018fast}. HM1 is the natural choice for many parties with an honest majority, but it requires a field. Workloads dominated by fixed-point arithmetic and comparisons, as in ML, therefore pay for emulating ring semantics.

\para{HM2: three-party replicated sharing.} With $n=3$ and $t=1$, each party holds two of three additive summands. A multiplication then costs one ring element per party and one round~\cite{araki2016high}, and $\Zl$ is natively supported. Malicious security with abort is obtained by verifying multiplications with sacrificed triples or distributed proofs~\cite{furukawa2017high,araki2017optimized,boneh2019zero}. ABY3 adds conversions between arithmetic, Boolean, and garbled representations and fixed-point truncation~\cite{mohassel2018aby3}. ML-specific protocols such as SecureNN (two parties plus a helper) and Falcon build on the same assumption~\cite{wagh2019securenn,wagh2021falcon}. The price is a \emph{fixed} topology of three servers, of which at most one may be corrupt.

\para{HM3: four-party protocols.} A fourth server makes malicious security cheap and strengthens output guarantees. With one corruption among four, every message can be cross-checked by an honest party, as introduced by Gordon et al.~\cite{gordon2018secure}. Trident~\cite{chaudhari2019trident} achieves fairness, FLASH~\cite{byali2019flash} and SWIFT~\cite{koti2021swift} achieve GOD, and Fantastic Four~\cite{dalskov2021fantastic} and Tetrad~\cite{koti2021tetrad} further reduce costs. Delaying and batching the consistency checks, however, can break security: Br{\"u}ggemann and Schneider attack Trident, Fantastic Four (including its MP-SPDZ implementation), and Quad, and replace the checks by a joint check with small overhead~\cite{bruggemann2026trying}. Beyond four parties, each party stores $\binom{n-1}{t}$ summands. Nevertheless, ring-based RSS has been shown to outperform field-based sharing for up to seven parties~\cite{baccarini2023multi}, and MPClan builds $n$-party honest-majority protocols on it~\cite{koti2023mpclan}.

\subsection{Dishonest-Majority Families}
\label{sec:dm}

\para{DM1: additive sharing with dealer-free preprocessing.} With $t\ge n/2$, information-theoretically secure computation of general functions is impossible in the plain model, so protocols rely on computationally generated preprocessing: every multiplication consumes a Beaver triple that the parties must produce themselves. Semi-honest two-party protocols produce triples from OT extension or additively homomorphic encryption~\cite{demmler2015aby}, and HE-based linear algebra combined with OT/VOLE-based non-linear layers underlies CrypTFlow2 and Cheetah~\cite{rathee2020cryptflow2,huang2022cheetah}. The \emph{SPDZ family} achieves malicious security with abort for any $t\le n-1$ by authenticating every share with the linear MAC of \S\ref{sec:background}. Its online phase is information-theoretic and nearly as fast as the semi-honest one; the cost lies in producing \emph{authenticated} triples:
\begin{itemize}[leftmargin=*,topsep=1pt,itemsep=1pt]
\item \emph{HE-based.} SPDZ~\cite{damgaard2012multiparty} uses somewhat homomorphic (BGV) encryption with zero-knowledge proofs of plaintext knowledge; a covert variant trades security for speed~\cite{damgaard2013practical}. Overdrive~\cite{keller2018overdrive} introduces \emph{LowGear}, based on pairwise linearly homomorphic encryption and efficient for few parties, and \emph{HighGear}, an improved global-key variant; TopGear further reduces the cost of the zero-knowledge proofs~\cite{baum2019topgear}, and Overdrive2k and MHz2k bring HE-based preprocessing to $\mathbb{Z}_{2^k}$~\cite{orsini2020overdrive2k,cheon2020mhz2k}.
\item \emph{OT-based.} MASCOT~\cite{keller2016mascot} replaces HE with correlated OT extension and is computationally light but communication-heavy. SPDZ$_{2^k}$~\cite{cramer2018spdz2k} brings the paradigm to $\mathbb{Z}_{2^k}$ by computing MACs modulo $2^{k+s}$, which roughly doubles the size of every share. Mixed-circuit primitives (daBits/edaBits) connect the arithmetic and Boolean worlds~\cite{escudero2020improved}.
\item \emph{PCG-based.} Ring-LPN PCGs produce authenticated triples with little communication~\cite{boyle2020correlated}; Le Mans~\cite{rachuri2022lemans} builds SPDZ-style preprocessing on PCGs and supports a changing set of parties (fluid MPC).
\end{itemize}

Preprocessing dominates end-to-end cost. Each multiplication consumes one triple, so triples must be generated and stored in proportion to the circuit size. Pairwise preprocessing scales quadratically in $n$, and abort is the only achievable output guarantee.

\para{DM2: Boolean sharing.} GMW evaluates AND gates with 1-out-of-4 OT or OT-generated bit triples~\cite{goldreich1987play,beaver1992efficient}. TinyOT~\cite{nielsen2012tinyot} authenticates bits with $\lambda$-bit MAC keys obtained from OT extension, yielding malicious security over $\Ftwo$. MiniMAC~\cite{damgaard2013minimac} amortizes authentication over SIMD-style blocks, and TinyTable~\cite{damgaard2017tinytable} evaluates lookup tables using function-dependent preprocessing. These protocols move little data online, but their round complexity grows with circuit depth, so they suffer under high latency.

\subsection{Garbling-Based Families}
\label{sec:gc}

\para{GC2: two-party garbling.} Yao's protocol has a constant number of rounds, and its communication is determined by the number of AND gates: $2\lambda$ bits with half-gates~\cite{zahur2015two} and about $1.5\lambda$ bits with three-halves garbling~\cite{rosulek2021three}. Three routes lead to malicious security. \emph{Cut-and-choose} sends many garbled circuits and opens a random subset~\cite{lindell2007efficient,lindell2016fast}. \emph{Dual execution} runs the protocol twice with roles swapped and leaks one bit~\cite{mohassel2006efficiency,huang2012quid}. \emph{Authenticated garbling} uses TinyOT-style authenticated triples, prepared in a function-dependent offline phase, so that a single garbled circuit suffices~\cite{wang2017authenticated,katz2018optimizing,dittmer2022authenticated}. Garbling suits Boolean workloads in high-latency networks, but arithmetic is costly: an $\ell$-bit multiplication needs $O(\ell^2)$ AND gates, compared with $O(\ell)$ for a comparison.

\para{GCn: multi-party garbling.} BMR has the parties jointly generate a garbled circuit using an inner MPC protocol and then evaluate it locally in a constant number of rounds~\cite{beaver1990round}. Later work instantiates the inner protocol with SPDZ~\cite{lindell2015efficient}, optimizes the semi-honest case~\cite{ben2016optimizing}, uses OT directly~\cite{hazay2017lowcost}, or extends authenticated garbling to many parties~\cite{wang2017global}. Garbled tables contain key material from every party, so their size and the offline cost grow with $n$.

\subsection{Dealer-Assisted Two-Party Computation}
\label{sec:da}

Many ML-oriented frameworks let a third party---a \emph{trusted dealer}, called ``trusted third party'' or ``crypto producer'' in practice---generate Beaver triples or FSS keys, so that the two computing parties only run the cheap online phase. FSS-based protocols use the dealer to obtain one-round comparisons and ReLUs with $O(\ell)$ bits of online communication~\cite{boyle2021function,ryffel2022ariann,jawalkar2024orca,gupta2024sigma}. Dealer-assisted 2PC is effectively a three-party protocol in which the dealer must neither collude with a computing party nor deviate; unlike HM2, this assumption is usually implicit and is not reflected in reported online costs. Generating FSS keys without a dealer requires running key generation inside a generic secure protocol~\cite{doerner2017scaling}, which remains far more expensive than dealer-based generation.

\subsection{Function-Dependent Preprocessing}
\label{sec:fdp}

Several families share one idea: if the {circuit} is known in advance, all randomness that depends only on the circuit topology can be prepared offline, and the online phase can operate on public masked values. Concretely, each wire $w$ is assigned a random mask $\lambda_w$ in shared form. Online, the parties hold the public value $m_w=x_w+\lambda_w$. For a multiplication gate $(u,v)\to w$, the offline phase additionally prepares a sharing of $\lambda_u\lambda_v$, so that the parties can compute a sharing of $m_w=m_um_v-m_u\lambda_v-m_v\lambda_u+\lambda_u\lambda_v+\lambda_w$ and open it with a single message per party. Public masked wire values go back to BMR~\cite{beaver1990round}, and function-dependent correlated randomness was formalized as one-time truth tables~\cite{ishai2013power}. Among concretely efficient protocols, the technique first appears in constant-round garbling-based protocols, whose garbled circuits are generated in a function-dependent offline phase~\cite{lindell2015efficient,wang2017authenticated}. Gordon et al.~\cite{gordon2018secure} adopted it as {masked evaluation} for four-party honest-majority computation. It subsequently appears in three-party (ASTRA~\cite{chaudhari2019astra}) and four-party (Trident, SWIFT~\cite{chaudhari2019trident,koti2021swift}) honest-majority protocols, in semi-honest two-party computation (ABY2.0~\cite{patra2021aby2}), in SPDZ (Turbospeedz~\cite{ben2019turbospeedz}), and in $n$-party honest-majority protocols~\cite{koti2023mpclan}. TinyTable~\cite{damgaard2017tinytable} applies the same principle to lookup tables. FSS keys can be viewed as its extreme form, with function-specific correlations for entire non-linear gates.
However, the preprocessing must be regenerated whenever the circuit changes. It cannot be shared across functions, and it moves a substantial part of the cost into a phase that benchmarks frequently omit.

\takeaway{The corruption model selects the family, and the source of preprocessing decides both efficiency and hidden trust. Non-colluding fixed servers (HM2/HM3/DA) buy online costs of one or a few elements per multiplication and cheap malicious security; tolerating a dishonest majority (DM1/DM2/GCn) moves the cost into authenticated preprocessing. The cheapest online phases (function-dependent masking, FSS) rely on circuit-specific or dealer-generated correlations, so a cost comparison is meaningful only if it states where preprocessing comes from and whether its cost is included.}

\section{Framework Landscape}
\label{sec:frameworks}

We group the 33 frameworks into three categories by their primary interface:
{\ding{182} \emph{General-purpose compilers and runtimes}}, which compile a high-level program for arbitrary functions to one or more protocols;
{\ding{183} \emph{Protocol libraries and garbling compilers}}, which expose primitives (OT, VOLE, garbling) or a single protocol through a low-level API on which other systems are built; and
{\ding{184} \emph{ML-oriented frameworks}}, which offer tensor APIs integrated with ML stacks.
Table~\ref{tab:frameworks} maps each framework onto the families of Table~\ref{tab:families} and records the guarantees it \emph{implements}; where these differ from the accompanying paper, a footnote explains the gap.

Table~\ref{tab:repo} lists repository metadata using the following rubric. Documentation (\textbf{Docs}) is rated \fullcirc{} if an official manual or API reference exists and matches the current code, \halfcirc{} if it exists but is partial or outdated, and \emptycirc{} otherwise; examples (\textbf{Ex.}) are rated analogously for runnable examples covering the main API. Stars are a single snapshot (28~November 2026) of the repository named in the table, not cumulative series. Licenses were checked in November 2026; maintenance status is reported in Table~\ref{tab:frameworks}.

\begin{table*}[t]
\centering
\caption{Validated map of open-source frameworks onto protocol families (Table~\ref{tab:families}); categorical entries checked against source code and documentation in November 2026. \textbf{Families}: IDs from Table~\ref{tab:families} (FD: function-dependent preprocessing; ``OT/VOLE'', ``ZK'': building blocks only). \textbf{$n$}: supported computing parties. \textbf{Adv.}: adversary models \emph{implemented in the public code}. \textbf{Prep.}: sources of correlated randomness (``dealer'' = an extra party trusted not to collude; ``helper'' = a third computing party that generates triples; ``fake''/``dummy'' = insecure, for benchmarking). \textbf{Status}: \stActive{} if the default branch received a commit in the last 12 months, \stInactive{} if not, if archived, or if the MPC component was removed. \textbf{Gap}: differences between implementation and paper/documentation (letters refer to the notes below).}
\label{tab:frameworks}
\vspace{-3mm}
\scriptsize
\setlength{\tabcolsep}{2.5pt}
\begin{adjustbox}{width=\textwidth}
\begin{tabular}{@{}c l l l l l l l c@{}}
\toprule
\textbf{Cat.} & \textbf{Framework} & \textbf{Families} & \textbf{$n$} & \textbf{Adv.} & \textbf{Domain} & \textbf{Prep.} & \textbf{Status} & \textbf{Gap}\\
\midrule
\multirow{14}{*}{\rotatebox{90}{\textbf{Compilers/runtimes}}}
& MP-SPDZ~\cite{keller2020mp} & HM1--3, DM1, DM2, GC2, GCn, DA, FD & 2--$n$ & \SH, \COV, \MAL & $\Fp$, $\Zl$, $\mathbb{F}_{2^k}$, $\Ftwo$ & OT, SHE, HM triples, dealer, fake & \stActive & --\\
& SCALE-MAMBA~\cite{scale-mamba} & HM1, HM2, DM1, GCn & $\ge2$ & \MAL & $\Fp$, $\Ftwo$ & SHE+ZK, OT, HM triples & \stInactive & a\\
& SPDZ-2~\cite{damgaard2013practical} & DM1 & $\ge2$ & \COV & $\Fp$, $\mathbb{F}_{2^k}$ & SHE (covert), fake & \stInactive & b\\
& FRESCO~\cite{FRESCO} & DM1, DM2 (TinyTable) & $\ge2$ & \MAL; \SH (TinyTable) & $\Fp$, $\mathbb{Z}_{2^{64}}$, $\Ftwo$ & OT (MASCOT), dummy & \stActive & c\\
& MPyC~\cite{mpyc-git} & HM1 & $\ge1$, $t<\frac{n}{2}$ & \SH & $\Fp$, $\mathbb{F}_{p^k}$ & none (PRSS) & \stActive & --\\
& MOTION~\cite{braun2022motion} & DM1, DM2, GC2, GCn, HM2 (ASTRA) & $\ge2$ & \SH & $\Zl$, $\Ftwo$ & OT & \stInactive & d\\
& ABY~\cite{demmler2015aby} & DM1, DM2, GC2 & 2 & \SH & $\Zl$, $\Ftwo$ & OT; opt.\ Paillier/DGK & \stActive & --\\
& PICCO~\cite{zhang2013picco} & HM1, HM2 (RSS, $n\le7$) & $\ge3$ & \SH & $\Fp$, $\Zl$ & none & \stActive & --\\
& Sharemind~\cite{bogdanov2008sharemind} & HM2 (3-party additive) & 3 & \SH & $\Zl$, $\Ftwo$ & n/a (emulator) & \stActive & e\\
& FairplayMP~\cite{ben2008fairplaymp} & GCn via HM1 & $\ge3$, $t<\frac{n}{2}$ & \SH & $\Ftwo$ & none (BGW) & \stInactive & --\\
& TASTY~\cite{henecka2010tasty} & GC2 + Paillier & 2 & \SH & $\mathbb{Z}_N$, $\Ftwo$ & OT ext., HE & \stInactive & --\\
& HPMPC~\cite{harthkitzerow2025trio} & HM2, HM3, FD & 3, 4 & \SH; \MAL (4PC) & $\Zl$, $\Ftwo$ & none (PRF) & \stActive & f\\
& JIFF~\cite{albab2019jiff} & HM1, DA & $\ge2$ & \SH & $\Fp$ & BGW triples; server as dealer & \stInactive & --\\
& HoneyBadgerMPC~\cite{lu2019honeybadgermpc} & HM1 & $\ge4$, $t<\frac{n}{3}$ & \MAL (robust online) & $\Fp$ & HM (double sharings) & \stInactive & --\\
\midrule
\multirow{8}{*}{\rotatebox{90}{\textbf{Libraries}}}
& EMP-toolkit~\cite{emp-toolkit} & GC2, GCn, OT/VOLE, ZK & 2--$n$ & \SH, \MAL & $\Ftwo$, $\Fp$ (ZK) & OT (IKNP, SoftSpoken, Ferret) & \stActive & g\\
& libOTe~\cite{libote} & OT/VOLE, DPF & 2 & \SH, \MAL & $\Ftwo$, $\mathbb{F}_{2^{128}}$, $\Fp$, $\mathbb{Z}_{2^{64}}$ & n/a & \stActive & --\\
& Swanky~\cite{swanky} & GC2, OT/VOLE, ZK & 2 & \SH, \MAL & $\Ftwo$, $\mathbb{F}_{2^k}$, $\Fp$ & OT & \stActive & --\\
& YACL~\cite{yacl-git} & OT/VOLE, DPF & 2 & \SH, \MAL & $\Ftwo$, $\Fp$ & n/a & \stActive & --\\
& mpz~\cite{mpz-git} & GC2, OT/VOLE, ZK & 2 & \SH (GC), \MAL (ZK) & $\Ftwo$, $\mathbb{F}_{2^k}$ & OT (KOS, Ferret) & \stActive & h\\
& Obliv-C~\cite{zahur2015obliv} & GC2 (Yao, dual ex.) & 2 & \SH, 1-bit leak & $\Ftwo$ & OT & \stInactive & i\\
& ObliVM~\cite{liu2015oblivm} & GC2 + ORAM & 2 & \SH & $\Ftwo$ & fake OT (default), OT & \stInactive & j\\
& TinyGarble~\cite{songhori2015tinygarble} & GC2 (sequential) & 2 & \SH & $\Ftwo$ & OT & \stActive & --\\
\midrule
\multirow{11}{*}{\rotatebox{90}{\textbf{ML-oriented}}}
& CrypTen~\cite{knott2021crypten} & DA; HM2 (opt.) & $\ge2$ & \SH & $\mathbb{Z}_{2^{64}}$ & dealer: party 0 (default) or TTP & \stInactive & k\\
& TF Encrypted~\cite{tf-encrypted} & DA (Pond), HM2 (SecureNN, ABY3) & 2+1, 3 & \SH & $\mathbb{Z}_{2^{64}}$, $\mathbb{Z}_{2^{128}}$ & dealer (Pond), PRF seeds & \stInactive & l\\
& PySyft~\cite{pysyft} & DA (only up to v0.7) & $\ge2$ & \SH & $\mathbb{Z}_{2^{64}}$ & dealer (crypto provider) & \stInactive & m\\
& Rosetta~\cite{Rosetta} & HM2 (SecureNN, Helix) & 3 & \SH & $\mathbb{Z}_{2^{64}}$, $\mathbb{Z}_{2^{128}}$ & helper & \stInactive & --\\
& SecretFlow-SPU~\cite{ma2023secretflow} & DA (SEMI2K), DM1 (Cheetah), HM2 & 2--$n$, 3 & \SH; \MAL (SWIFT, exp.) & $\mathbb{Z}_{2^{32/64/128}}$ & dealer: party 0 (default) or TTP; HE+OT (Cheetah) & \stActive & n\\
& EzPC~\cite{chandran2019ezpc} & DM1 (SCI), HM2 (Porthos), DA (FSS) & 2, 3 & \SH; \MAL (SGX) & $\Zl$, $\Fp$ & OT/HE (SCI), helper, dealer (FSS) & \stInactive & o\\
& ABY3~\cite{mohassel2018aby3} & HM2 & 3 & \SH & $\mathbb{Z}_{2^{64}}$, $\Ftwo$ & none & \stActive & p\\
& SecureNN~\cite{wagh2019securenn} & HM2 (2 + helper) & 3 & \SH & $\mathbb{Z}_{2^{64}}$, $\mathbb{Z}_{67}$ & helper & \stInactive & q\\
& Falcon~\cite{wagh2021falcon} & HM2 & 3 & \SH; \MAL (inert) & $\mathbb{Z}_{2^{32}}$, $\mathbb{Z}_{67}$ & zeros (stub) & \stInactive & r\\
& Piranha~\cite{watson2022piranha} & HM2, HM3 & 2--4 & \SH & $\mathbb{Z}_{2^{64}}$, $\Ftwo$ & constants (stub) & \stInactive & s\\
& CryptGPU~\cite{tan2021cryptgpu} & HM2 & 3 & \SH & $\mathbb{Z}_{2^{64}}$, $\Ftwo$ & none (PRZS) & \stInactive & --\\
\bottomrule
\end{tabular}
\end{adjustbox}
\begin{flushleft}\scriptsize\vspace{-1mm}
\textbf{a}~Default setup generates MAC and FHE keys centrally; distributed key generation is a separate program. Unmaintained since June 2022.
\textbf{b}~Archived; only the covert offline phase feeds the online phase (MASCOT/Overdrive offline for benchmarking only).
\textbf{c}~SPDZ$_{2^k}$ suite ships only dummy preprocessing; TinyTable only in its semi-honest version.
\textbf{d}~ABY2.0 is implemented in the separate MOTION2NX code base, not in MOTION.
\textbf{e}~Public SDK runs the protocol in a single emulated runtime; the networked implementation is commercial.
\textbf{f}~Malicious four-party consistency checks print a warning but never abort; the fix for the attacks on Quad and Fantastic Four~\cite{bruggemann2026trying} exists only on a development branch; pairwise PRF seeds default to a fixed constant.
\textbf{g}~Authenticated-garbling repositories archived in Nov.~2026 and replaced by a rewrite described as not yet audited.
\textbf{h}~Scope limited to TLSNotary (README: not for general use); garbling is semi-honest only.
\textbf{i}~TinyOT-style (NNOB) code present but disabled in all builds.
\textbf{j}~Fake OT, which sends both wire labels to the evaluator, is the default (\texttt{Flag.FakeOT}); real OT extension requires editing the source.
\textbf{k}~Archived. The default dealer is party~0, which generates triples in the clear and thus learns all opened inputs; an HE-based provider exists only as a stub.
\textbf{l}~README mentions homomorphic encryption, but the Paillier package does not work with core TF Encrypted.
\textbf{m}~MPC removed in v0.8.0 (2023); the companion SyMPC library is inactive since 2022.
\textbf{n}~Default SEMI2K dealer is party~0, flagged in code as unsafe for production; SEMI2K offers no dealer-free option.
\textbf{o}~SGX-based Aramis defaults to SGX debug mode.
\textbf{p}~Paper also presents malicious protocols; the repository implements only semi-honest ones.
\textbf{q}~Paper claims privacy against one malicious server; code has no malicious checks. No license file.
\textbf{r}~Precomputed values are zeros, so matrix products are reconstructed in the clear; malicious checks never abort. No license file.
\textbf{s}~Resharing uses an all-zero mask and preprocessing uses constants: suitable for performance measurement only.
\end{flushleft}
\vspace{-4mm}
\end{table*}

\begin{table}[t]
\centering
\caption{Repository metadata. \textbf{Repository}: path on \texttt{github.com}. \textbf{Docs}/\textbf{Ex.}: documentation and examples (\fullcirc~complete and current, \halfcirc~partial or outdated, \emptycirc~none). \textbf{Stars}: GitHub snapshot of 28~November 2026. %
}
\label{tab:repo}
\vspace{-3mm}
\scriptsize
\setlength{\tabcolsep}{2pt}
\begin{adjustbox}{max width=\columnwidth}
\begin{tabular}{@{}l l l c c l r@{}}
\toprule
\textbf{Framework} & \textbf{Repository} & \textbf{License} & \textbf{Docs} & \textbf{Ex.} & \textbf{Lang.} & \textbf{Stars}\\
\midrule
\multicolumn{7}{@{}c}{{General-purpose compilers and runtimes}}\\
MP-SPDZ & \url{data61/MP-SPDZ} & BSD & \fullcirc & \fullcirc & C++/Python & 1.2k\\
SCALE-MAMBA & \url{KULeuven-COSIC/SCALE-MAMBA} & BSD-style & \fullcirc & \halfcirc & C++/Rust/Python & 266\\
SPDZ-2 & \url{bristolcrypto/SPDZ-2} & BSD-style & \halfcirc & \halfcirc & C++/Python & 221\\
FRESCO & \url{aicis/fresco} & MIT & \fullcirc & \halfcirc & Java & 142\\
MPyC & \url{lschoe/mpyc} & MIT & \halfcirc & \halfcirc & Python & 417\\
MOTION & \url{encryptogroup/MOTION} & MIT & \fullcirc & \halfcirc & C++ & 95\\
ABY & \url{encryptogroup/ABY} & LGPL & \fullcirc & \fullcirc & C++ & 498\\
PICCO & \url{applied-crypto-lab/picco} & GPL & \fullcirc & \halfcirc & C/C++ & 12\\
Sharemind & \url{sharemind-sdk/build-sdk} & GPL/LGPL & \fullcirc & \fullcirc & C++/SecreC & 17\\
FairplayMP & \url{FaiplayMP/FairplayMP} & none & \halfcirc & \halfcirc & Java & 47\\
TASTY & \url{encryptogroup/tasty} & GPL & \halfcirc & \halfcirc & Python & 10\\
HPMPC & \url{chart21/hpmpc} & MIT & \fullcirc & \fullcirc & C++ & 35\\
JIFF & \url{multiparty/jiff} & MIT & \halfcirc & \fullcirc & JavaScript & 275\\
HoneyBadgerMPC & \url{initc3/HoneyBadgerMPC} & GPL & \halfcirc & \halfcirc & Python/Rust & 137\\
\midrule
\multicolumn{7}{@{}c}{{Protocol libraries and garbling compilers}}\\
EMP-toolkit & \url{emp-toolkit/emp-tool} & Apache & \emptycirc & \halfcirc & C++ & 250\\
libOTe & \url{osu-crypto/libOTe} & MIT-style & \fullcirc & \fullcirc & C++ & 508\\
Swanky & \url{GaloisInc/swanky} & MIT & \emptycirc & \emptycirc & Rust & 369\\
YACL & \url{secretflow/yacl} & Apache & \halfcirc & \halfcirc & C++ & 128\\
mpz & \url{tlsnotary/mpz2} & MIT/Apache & \halfcirc & \emptycirc & Rust & 304\\
Obliv-C & \url{samee/obliv-c} & BSD-style & \fullcirc & \halfcirc & C & 184\\
ObliVM & \url{oblivm/ObliVMLang} & none & \emptycirc & \halfcirc & Java & 65\\
TinyGarble & \url{esonghori/TinyGarble} & GPL & \emptycirc & \halfcirc & C/C++ & 130\\
\midrule
\multicolumn{7}{@{}c}{{ML-oriented frameworks}}\\
CrypTen & \url{facebookresearch/CrypTen} & MIT & \fullcirc & \fullcirc & Python & 1.6k\\
TF Encrypted & \url{tf-encrypted/tf-encrypted} & Apache & \fullcirc & \fullcirc & Python & 1.2k\\
PySyft & \url{OpenMined/PySyft} & Apache & \fullcirc & \fullcirc & Python & 10.1k\\
Rosetta & \url{LatticeX-Foundation/Rosetta} & LGPL & \halfcirc & \halfcirc & C++/Python & 550\\
SecretFlow-SPU & \url{secretflow/spu} & Apache & \fullcirc & \fullcirc & Python/C++ & 331\\
EzPC & \url{mpc-msri/EzPC} & MIT & \fullcirc & \halfcirc & C++ & 452\\
ABY3 & \url{ladnir/aby3} & MIT & \fullcirc & \halfcirc & C++ & 214\\
SecureNN & \url{snwagh/securenn-public} & none & \halfcirc & \emptycirc & C++ & 130\\
Falcon & \url{snwagh/falcon-public} & none & \halfcirc & \emptycirc & C++ & 95\\
Piranha & \url{ucbrise/piranha} & MIT & \halfcirc & \halfcirc & C++/CUDA & 108\\
CryptGPU & \url{jeffreysijuntan/CryptGPU} & none & \halfcirc & \halfcirc & Python & 94\\
\bottomrule
\end{tabular}
\end{adjustbox}
\vspace{-3mm}
\end{table}

\subsection{Findings}

\para{Claimed and implemented guarantees often differ.} Table~\ref{tab:frameworks} records a gap for 19 of the 33 frameworks. For 15 of them, the public code provides weaker guarantees than the accompanying paper or documentation suggests; the remaining four concern scope or code organization (notes d, g, h, i). The 15 gaps are of four kinds:
(i) \emph{Missing malicious variants.} The ABY3 repository ships only the semi-honest protocols of a paper that also presents malicious ones~\cite{mohassel2018aby3}; the SecureNN code contains none of the checks behind its claimed privacy against a malicious server; and FRESCO implements only the semi-honest version of TinyTable. Falcon performs its malicious-security checks but never aborts, and HPMPC's malicious four-party protocols print a warning instead of aborting; HPMPC's main branch also lacks the fix for the recently published attacks on Quad and Fantastic Four~\cite{bruggemann2026trying}, which MP-SPDZ's Rep4 includes.
(ii) \emph{Insecure defaults.} SCALE-MAMBA's default setup generates MAC and FHE keys centrally, and secure distributed key generation is a separate, optional program. In CrypTen and in SecretFlow-SPU's SEMI2K protocol, the default dealer is computing party~0, which generates Beaver triples in the clear and therefore learns every value opened during multiplication (SPU's code flags this mode as unsafe for production). EzPC's SGX-based malicious backend defaults to SGX debug mode, and ObliVM's garbled circuits use a fake OT that hands both wire labels to the evaluator unless the source is edited.
(iii) \emph{Incomplete preprocessing.} FRESCO's SPDZ$_{2^k}$ suite ships only dummy (insecure) preprocessing. In SPDZ-2, only the covert offline phase produces data the online phase can consume; its MASCOT and Overdrive offline phases exist for benchmarking. Falcon and Piranha replace preprocessing by zeros or constants and evaluate only the online phase; in Falcon this reconstructs matrix products in the clear.
(iv) \emph{Documentation and scope.} Sharemind's public SDK runs its three-party protocol in a single emulated runtime, whereas the networked implementation is commercial. TF Encrypted's README advertises homomorphic encryption that its core does not use, and PySyft removed MPC entirely in v0.8.0 (2023) while remaining widely cited as an MPC framework.
None of these gaps is a vulnerability in itself. Each, however, changes what a user who cites the framework's paper actually obtains.

\para{Insecure preprocessing paths are common and easy to misuse.} For benchmarking, many frameworks provide preprocessing that is generated in the clear or by a single party: MP-SPDZ's \texttt{Fake-Offline} (only in builds with \texttt{-DINSECURE}), FRESCO's \texttt{DUMMY} strategy, SPDZ-2's fake offline phase, Swanky's dummy OT, and ObliVM's fake OT, which is even its default. These paths are legitimate for measuring an online phase, but results obtained with them must be labelled as such. \S\ref{sec:benchmark} shows that frameworks place preprocessing differently relative to their online phase, so the phases behind a reported figure cannot be inferred without such information.

\para{ML-oriented frameworks rely on dealers and helpers.} Seven of the eleven ML-oriented frameworks base at least one of their main protocols on a dealer (CrypTen, TF Encrypted's Pond, PySyft, SecretFlow-SPU's SEMI2K, EzPC's FSS back ends) or on a helper party that generates triples (SecureNN, Rosetta, EzPC's Porthos), which turns a two-party protocol into an honest-majority three-party one (HM2). The other four (ABY3, Falcon, Piranha, CryptGPU) use three-party replicated sharing, and two of them (Falcon, Piranha) ship stub preprocessing. Where the default dealer is a computing party (CrypTen, SEMI2K), the default configuration is suitable only for functional testing. Secure deployment requires an external dealer---an additional non-colluding party that the threat model must name. Among the ML-oriented frameworks, dealer-free two-party computation is available only in EzPC's SCI (CrypTFlow2) and SecretFlow-SPU's Cheetah.

\para{Dishonest-majority malicious MPC depends on very few code bases.} MP-SPDZ implements protocols from all eight families, including every SPDZ variant discussed in \S\ref{sec:dm} except the PCG-based Le Mans, the four-party Rep4 protocol (Fantastic Four), the function-dependent three-party protocols Astra and Trio~\cite{chaudhari2019astra,harthkitzerow2025trio,keller2025rep3}, and a dealer model. Among the maintained frameworks, only FRESCO additionally offers SPDZ with secure (MASCOT) preprocessing; SCALE-MAMBA has not been maintained since June 2022, and SPDZ-2 is archived. For the malicious two- and multi-party garbling families, EMP-toolkit replaced its authenticated-garbling repositories with a rewrite in November 2026 that its README describes as not yet audited, and Swanky implements authenticated garbling for two parties. The community therefore depends on a handful of research groups for actively secure, dishonest-majority MPC.

\para{Maintenance is bimodal.} At our November 2026 validation, 15 frameworks were active and 18 inactive (shown in Table~\ref{tab:frameworks}). Among the eleven ML-oriented frameworks, only SecretFlow-SPU and ABY3 are both active and still ship MPC: CrypTen is archived, TF Encrypted, Rosetta, EzPC, SecureNN, Falcon, Piranha, and CryptGPU are inactive, and PySyft no longer contains MPC. Inactive frameworks include widely cited ones (FairplayMP, ObliVM, Obliv-C, SCALE-MAMBA), and protocols released only as paper artifacts typically stop receiving commits soon after publication. Conversely, several long-lived research code bases (ABY, PICCO, TinyGarble) received commits in 2026.

\para{Popularity does not track capability.} GitHub stars concentrate on ML-oriented frameworks (Table~\ref{tab:repo}). Yet the most-starred one, PySyft (10.1k stars), no longer ships MPC, and the next two, CrypTen (1.6k) and TF Encrypted (1.2k), are archived or inactive. MP-SPDZ, which implements all eight families, has fewer stars than any of them. Stars thus measure reach in the ML community rather than the availability of maintained MPC.
Table~\ref{tab:guide} condenses Tables~\ref{tab:families} and~\ref{tab:frameworks} into the \emph{maintained} options for each trust model. Malicious dishonest-majority arithmetic has two maintained options, and dealer-assisted computation is secure only with an external dealer.
\begin{table*}[t]
\centering
\caption{Maintained options per trust model.}
\label{tab:guide}
\vspace{-3mm}
\scriptsize
\setlength{\tabcolsep}{2.5pt}
\begin{tabular}{@{}p{3.2cm} p{9.6cm} p{4.4cm}@{}}
\toprule
\textbf{Trust model} & \textbf{Maintained options} & \textbf{Caveat}\\
\midrule
Dishonest maj., \MAL, arithmetic & MP-SPDZ (MASCOT, SPDZ$_{2^k}$, LowGear/HighGear); FRESCO (SPDZ with MASCOT) & abort only; costly preprocessing\\
Dishonest maj., \MAL, Boolean & MP-SPDZ (Tiny/Tinier, BMR); EMP-toolkit (authenticated garbling); Swanky (2PC authenticated garbling) & EMP rewrite not yet audited\\
Dishonest maj., \SH & MP-SPDZ (Semi2k, Hemi, Temi, Yao); ABY; SecretFlow-SPU (Cheetah); EMP-toolkit (sh2pc); TinyGarble & ABY README: experimental\\
Honest maj., $n=3$ & MP-SPDZ (Rep3 \SH; Mal-Rep, PS-Rep, SY-Rep \MAL; Astra, Trio); HPMPC (Trio and others, \SH); ABY3, SecretFlow-SPU (ABY3, \SH); PICCO (RSS, \SH) & three non-colluding servers\\
Honest maj., $n=4$ & MP-SPDZ (Rep4, \MAL, with the fix of~\cite{bruggemann2026trying}) & HPMPC's 4PC checks do not abort\\
Honest maj., $n\ge5$ & MP-SPDZ (Shamir, Mal-Shamir, ATLAS); MPyC (\SH); PICCO (\SH; RSS for $n\in\{5,7\}$) & field-based except PICCO RSS\\
2PC + dealer & MP-SPDZ (Dealer); SecretFlow-SPU (SEMI2K with external TTP, source build only) & dealer must be external\\
\bottomrule
\end{tabular}
\vspace{-4mm}
\end{table*}

\takeaway{Before relying on a framework's security claim, check the repository rather than the paper. Determine which protocols are compiled in by default, whether preprocessing is generated securely or by a dealer, and whether the configuration is maintained. Our dataset records these attributes for 33 frameworks.}

\section{Benchmarking}
\label{sec:benchmark}

We run three experiments under one measurement methodology. \ding{182} compares the protocol families of Table~\ref{tab:families} \emph{inside a single code base}, so that differences reflect protocols rather than engineering. \ding{183} compares \emph{the same protocol class across frameworks}, isolating implementation effects. \ding{184} measures two workloads that dominate ML applications. The goal is not a leaderboard, which Table~\ref{tab:families} shows to be ill-posed across trust models. Instead we ask which differences are inherent to protocols, which are due to implementations, and what drives WAN cost.

\subsection{Experimental Setup}
\label{sec:benchmethod}

\para{Testbed and network.} All parties run on one host (Intel i9-12900K, 125\,GB RAM, Ubuntu~20.04). Each party process is pinned to its own performance core with its SMT sibling idle and uses one compute thread (ABY: two cores, \S\ref{sec:benchfindings}). The network proxy runs on a separate core. We emulate the network with a user-space proxy (via an \texttt{LD\_PRELOAD} shim) that applies the configured rate and one-way delay to each party's outgoing traffic. With the settings used throughout (i.e., LAN: 0.1\,ms RTT and 1\,Gbps; WAN: 80\,ms RTT and 40\,Mbps) calibrations before and after each campaign measured RTTs of 0.10$\sim$0.12\,ms and 80.0$\sim$80.2\,ms and bulk throughputs of 999.5$\sim$999.9 and 38.5$\sim$39.2\,Mbit/s.

\para{Benchmark measurement.} Party~0 holds $x$ and party~1 holds $y$, each a vector of $N\in\{2^{10},2^{14}\}$ 64-bit values. We evaluate element-wise \texttt{add}, \texttt{mult}, \texttt{cmp} ($x<y$), and \texttt{eq}, plus a $128\times128$ matrix product and a ReLU on $2^{14}$ values. The timed region starts at a synchronization point \emph{after} input sharing and ends when the output shares exist and all deferred work has completed; it excludes output reconstruction. In MP-SPDZ, this requires forcing the batched MAC and multiplication checks of malicious protocols (\texttt{check\_point}). We take the maximum over computing parties, repeat each configuration 3--5 times, and report the median. Every run's output is checked against a plaintext reference. To quantify run-to-run variation, we compute the coefficient of variation $\mathrm{CV}=\sigma/\mu$, where $\sigma$ and $\mu$ are the standard deviation and mean of a configuration's running times. A CV closer to 0 indicates more stable results, and as a relative measure it is comparable across operations whose running times differ by orders of magnitude. The median CV is 2--7\% (LAN), 0.3--0.4\% (WAN), with the largest variation for sub-millisecond operations. Communication is the total over parties in the timed region. %

\para{Preprocessing.} Where a framework separates an offline phase (ABY, EMP, CrypTen, SCI's one-time setup, MP-SPDZ's Astra/Trio), that phase is excluded and reported separately. MP-SPDZ's dishonest-majority protocols generate preprocessing on demand, so their figures \emph{include} it (marked $\ast$). Table~\ref{tab:benchconfig} lists versions, encodings, and boundaries per framework. Fixed-point frameworks use 16 (CrypTen, TF Encrypted's ABY3) or 18 (SPU) fractional bits, or TF Encrypted's default base-3 encoding (Pond, SecureNN), and their \texttt{mult} includes truncation. For TF Encrypted we subtract the measured cost of an empty remote call, a dispatch overhead of TensorFlow that every operation pays.

\begin{table*}[t]
\centering
\caption{Benchmark configuration. %
}
\label{tab:benchconfig}
\vspace{-3mm}
\scriptsize
\setlength{\tabcolsep}{3pt}
\begin{tabular}{@{}l p{2.6cm} p{3.2cm} p{2.9cm} p{3.9cm} p{2.6cm}@{}}
\toprule
\textbf{Framework} & \textbf{Version} & \textbf{Protocols measured} & \textbf{Domain} & \textbf{Prep.} & \textbf{Comm.}\\
\midrule
MP-SPDZ & 0.4.4 (official binaries) & 21 protocols of Fig.~\ref{fig:e1} (Rep3 also with local share conversion, \texttt{-Z 3}) & $\mathbb{Z}_{2^{64}}$, 128-bit $\Fp$, or 64-bit Boolean; integers & generated on demand inside the timed region; Astra/Trio: separate prep phase & timer bytes (arithmetic); proxy bytes (binary, Astra/Trio)\\
CrypTen & 0.4.1, torch 1.13.1 (gloo) & Beaver with external TTP; Beaver with party-0 dealer & $\mathbb{Z}_{2^{64}}$, 16 fractional bits & tuples generated before the timed region (reported separately) & CrypTen counters\\
SecretFlow-SPU & 0.9.5 (pip) & SEMI2K (party-0 dealer), ABY3, Cheetah & $\mathbb{Z}_{2^{64}}$, 18 fractional bits & SEMI2K dealer and Cheetah OT/HE work on demand inside the timed region & link statistics\\
TF Encrypted & 0.9.1, TensorFlow 2.9.1 & ABY3; Pond and SecureNN (+ crypto producer) & $\mathbb{Z}_{2^{64}}$, 16 fractional bits (ABY3) & producer inside the timed region; TF dispatch cost subtracted & not reported\\
MPyC & 0.10 & Shamir, $t=1$ & 96-bit prime field, \texttt{SecInt(64)} & PRSS, no preprocessing & MPyC counter\\
SCI (EzPC) & commit f24bf3e & SCI-OT, SCI-HE & $\mathbb{Z}_{2^{64}}$ / 41-bit prime & none; one-time OT/HE setup excluded & IOPack counter\\
EMP-toolkit & emp-tool 0.3.1, emp-ot 0.3.0, emp-sh2pc 0.3.0 & semi-honest Yao (half-gates) & 64-bit Boolean circuits & base-OT setup excluded; garbling online & NetIO counter\\
ABY & commit 167f5d5 & A+Y, A+B (SIMD) & $\mathbb{Z}_{2^{64}}$ / Boolean & setup phase (OT triples, garbling) excluded, reported separately & ABY counters\\
ABY3 & commit 65bbf2f (+2 fixes) & replicated sharing; A2B comparisons & $\mathbb{Z}_{2^{64}}$; integers & none (PRF-based) & channel bytes\\
\bottomrule
\end{tabular}
\vspace{-3mm}
\end{table*}

\begin{figure}[t]
\centering
\includegraphics[width=\columnwidth]{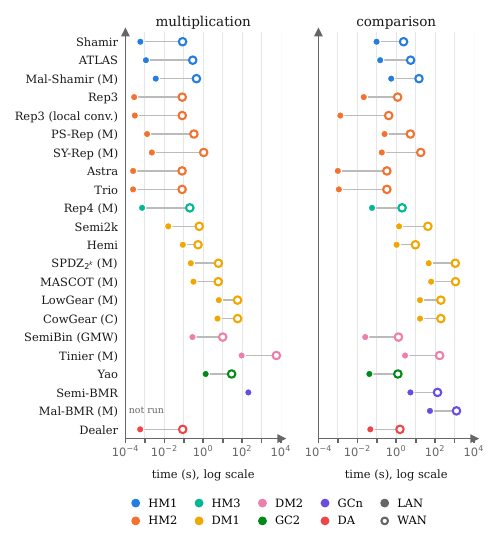}
\vspace{-6mm}
\caption{protocol families inside one code base (MP-SPDZ 0.4.4, $N=2^{10}$; BMR: $N=64$). (M)/(C) = malicious/covert. Dishonest-majority protocols include on-demand preprocessing; Astra/Trio show the online phase only. Full infomation, including communication and rounds, is given in Table~\ref{tab:e1full} (Appendix~\ref{app:e1full}).}
\label{fig:e1}
\vspace{-3mm}
\end{figure}

\subsection{Protocol Families in One Code Base}
\label{sec:e1}

Figure~\ref{fig:e1} shows MP-SPDZ's 21 protocols on $2^{10}$ multiplications and comparisons. Three patterns stand out.
\emph{(i) Honest-majority protocols are cheapest.} Rep3 multiplies in 0.28\,ms (LAN) and one message exchange (83\,ms WAN), and compares in 21\,ms with 4.5\,MB. Function-dependent preprocessing (Astra, Trio) cuts the online cost of comparisons to 1.0--1.1\,ms and 0.11\,MB, with a further 0.09\,MB offline: 41$\times$ less online communication than Rep3, and 0.33\,s instead of 1.17\,s over WAN. Most of this gap is a compiler default: with local share conversion (each party converts its arithmetic shares to binary shares locally~\cite{mohassel2018aby3}; compiler option \texttt{-Z 3}), Rep3 compares in 1.3\,ms with 0.12\,MB, less than Astra's online plus offline traffic (0.20\,MB), in line with~\cite{keller2025rep3}.
\emph{(ii) The price of malicious security follows the corruption model.} For LAN comparisons, the malicious honest-majority protocols cost 2.7$\times$ (Rep4, four parties), 5.6$\times$ (Mal-Shamir), and 12$\times$ (PS-Rep) their semi-honest counterparts. In the dishonest-majority setting, SPDZ$_{2^k}$ costs 34$\times$ Semi2k (46.7 vs.\ 1.39\,s; 6.8\,GB vs.\ 256\,MB), Tinier 112$\times$ GMW, and Mal-BMR 10$\times$ Semi-BMR.
\emph{(iii) Over WAN, rounds and the source of preprocessing dominate.} SY-Rep compares faster than PS-Rep over LAN (0.18 vs.\ 0.25\,s), but its 410 rounds make it 3.4$\times$ slower over WAN. OT-based SPDZ$_{2^k}$ and MASCOT need 1079\,s and 1106\,s for $2^{10}$ comparisons (6.8--9.0\,GB). HE-based LowGear needs 195\,s (0.68\,GB) because it produces triples in large HE batches. The same batching makes its LAN multiplications 28$\times$ slower than SPDZ$_{2^k}$'s at $N=2^{10}$, where one batch serves few products; at $N=2^{14}$ LowGear's cost per product falls 19$\times$ (Hemi's 10$\times$), whereas that of the OT-based arithmetic protocols, and of all arithmetic dishonest-majority comparisons, changes by at most 1.2$\times$. This reproduces the published trade-off between OT-based (communication-heavy) and HE-based SPDZ preprocessing~\cite{keller2016mascot,keller2018overdrive}.
Finally, MP-SPDZ's BMR implementation sends about 31\,MB per comparison even with semi-honest security (2\,GB for 64 comparisons). A 64-bit product costs about 1\,GB (Semi-BMR: 67\,GB and 207\,s for 64 products on LAN), so the multi-party garbling family is impractical in this code base.

\takeaway{Measured inside one code base, the cost of malicious security tracks the corruption model of \S\ref{sec:protocols}. With an honest majority it is a small factor, below 3$\times$ with four parties. With a dishonest majority it is one to two orders of magnitude, almost entirely due to authenticated preprocessing.}

\subsection{One Protocol Class, Many Implementations}
\label{sec:e2}

\begin{table}[t]
\centering
\caption{The same protocol classes across frameworks, $N=2^{10}$ 64-bit values. $^\ast$Includes on-demand OT/HE triple generation. $^\ddagger$Default dealer is computing party~0, which is insecure (\S\ref{sec:frameworks}). ``2+1'': two computing parties plus a dealer or helper.}
\label{tab:bench}
\vspace{-3mm}
\scriptsize
\setlength{\tabcolsep}{2.1pt}
\begin{tabular}{@{}l c rrr rrr rrr@{}}
\toprule
& & \multicolumn{3}{c}{\textbf{LAN (ms)}} & \multicolumn{3}{c}{\textbf{WAN (s)}} & \multicolumn{3}{c}{\textbf{Comm.\ (MB)}}\\
\cmidrule(lr){3-5}\cmidrule(lr){6-8}\cmidrule(l){9-11}
\textbf{Framework (protocol)} & \textbf{$n$} & \texttt{mult} & \texttt{cmp} & \texttt{eq} & \texttt{mult} & \texttt{cmp} & \texttt{eq} & \texttt{mult} & \texttt{cmp} & \texttt{eq}\\
\midrule
\multicolumn{11}{c}{Two parties with a dealer (DA), semi-honest}\\
CrypTen (TTP) & 2+1 & 0.915 & 12.4 & 10.4 & 0.165 & 1.33 & 1.15 & 0.0328 & 0.442 & 0.213\\
CrypTen (P0 dealer)$^\ddagger$ & 2 & 0.860 & 9.94 & 12.7 & 0.164 & 1.34 & 1.15 & 0.0328 & 0.442 & 0.213\\
SPU SEMI2K (P0 dealer)$^\ddagger$ & 2 & 2.42 & 4.27 & 4.89 & 0.0870 & 0.337 & 0.344 & 0.0410 & 0.115 & 0.213\\
TF Encrypted Pond & 2+1 & 1.86 & -- & -- & 0.257 & -- & -- & n/r & -- & --\\
MP-SPDZ Dealer & 2+1 & 0.574 & 46.6 & 27.3 & 0.0882 & 1.55 & 1.08 & 0.0410 & 5.48 & 3.07\\
\midrule
\multicolumn{11}{c}{Two parties, dealer-free arithmetic sharing (DM1), semi-honest}\\
MP-SPDZ Semi2k (OT)$^\ast$ & 2 & 15.9 & 1392 & 741 & 0.623 & 42.1 & 22.9 & 2.15 & 256 & 135\\
MP-SPDZ Hemi (HE)$^\ast$ & 2 & 89.2 & 1041 & 584 & 0.540 & 9.64 & 5.77 & 3.21 & 57.7 & 31.9\\
SPU Cheetah (HE+OT) & 2 & 2.86 & 14.8 & 15.4 & 0.169 & 0.832 & 0.426 & 0.0360 & 0.0842 & 0.0486\\
SCI-OT (CrypTFlow2) & 2 & 12.1 & 18.8 & 12.6 & 0.350 & 0.539 & 0.492 & 2.69 & 1.08 & 0.849\\
SCI-HE (CrypTFlow2) & 2 & 10.8 & 16.3 & 8.60 & 0.191 & 0.619 & 0.513 & 0.524 & 1.09 & 0.559\\
ABY (A+Y) & 2 & 0.388 & 66.3 & 69.8 & 0.0446 & 1.27 & 1.28 & 0.0328 & 6.31 & 6.31\\
ABY (A+B) & 2 & -- & 67.6 & 65.3 & -- & 1.61 & 1.52 & -- & 6.40 & 6.34\\
\midrule
\multicolumn{11}{c}{Two parties, Boolean circuits (GC2/DM2), semi-honest}\\
EMP sh2pc (Yao) & 2 & 1076 & 18.7 & 18.4 & 26.9 & 0.501 & 0.501 & 134 & 2.10 & 2.10\\
MP-SPDZ Yao & 2 & 1327 & 41.5 & 25.7 & 28.7 & 1.21 & 0.793 & 141 & 4.10 & 2.00\\
MP-SPDZ SemiBin (GMW)$^\ast$ & 2 & 278 & 25.4 & 15.1 & 10.0 & 1.30 & 1.02 & 41.5 & 3.16 & 2.10\\
\midrule
\multicolumn{11}{c}{Three parties, honest majority (HM1/HM2), semi-honest}\\
MP-SPDZ Rep3 & 3 & 0.281 & 21.4 & 20.6 & 0.0833 & 1.17 & 0.993 & 0.0246 & 4.53 & 3.10\\
MP-SPDZ Rep3 (local conv.) & 3 & 0.305 & 1.33 & 2.11 & 0.0833 & 0.410 & 0.891 & 0.0246 & 0.118 & 0.145\\
ABY3 & 3 & 0.171 & 1.34 & 1.80 & 0.0441 & 0.334 & 0.578 & 0.0246 & 0.152 & 0.176\\
SPU ABY3 & 3 & 3.05 & 5.10 & 5.16 & 0.167 & 0.337 & 0.411 & 0.0532 & 0.111 & 0.0635\\
TF Encrypted ABY3 & 3 & 3.07 & 6.27 & 9.17 & 0.294 & 0.410 & 0.454 & n/r & n/r & n/r\\
TF Encrypted SecureNN & 2+1 & 3.36 & 19.6 & -- & 0.256 & 0.620 & -- & n/r & n/r & --\\
MP-SPDZ Astra (FD) & 3 & 0.249 & 0.994 & 1.98 & 0.0817 & 0.328 & 0.814 & 0.0484 & 0.111 & 0.131\\
MP-SPDZ Shamir & 3 & 0.587 & 97.6 & 82.2 & 0.0867 & 2.38 & 2.18 & 0.0492 & 14.7 & 11.9\\
MPyC Shamir & 3 & 2.05 & 468 & 315 & 0.0501 & 1.58 & 1.25 & 0.0901 & 11.6 & 10.6\\
\bottomrule
\end{tabular}
\vspace{-3mm}
\end{table}

Table~\ref{tab:bench} groups frameworks by protocol class.
\emph{Dealer-assisted protocols:} They are the fastest two-party option: SPU's SEMI2K compares in 4\,ms (LAN) and 0.34\,s (WAN). It does so, however, only with its default party-0 dealer, which is insecure (\S\ref{sec:frameworks}). CrypTen with an external TTP needs 12\,ms and 1.33\,s; its WAN cost is dominated by the two round trips that gloo needs per opening.
\emph{Two parties without a dealer:} Results span two orders of magnitude. SPU's Cheetah (15\,ms, 0.08\,MB) and SCI (16--19\,ms, 1.1\,MB) are fastest. ABY needs 66\,ms (6.3\,MB), and MP-SPDZ's Semi2k and Hemi 1.0--1.4\,s; unlike the other rows, these include OT/HE triple generation (Table~\ref{tab:benchconfig}). Over WAN, SCI-OT is fastest (0.54\,s), followed by SCI-HE (0.62\,s), Cheetah (0.83\,s), and ABY (1.27\,s).
\emph{Garbling:} EMP and MP-SPDZ's Yao differ by about 2$\times$ (19 vs.\ 42\,ms per $2^{10}$ comparisons). A 64-bit garbled multiplication is bandwidth-bound over WAN: EMP sends 134\,MB (both directions) in 26.9\,s, which saturates the 40\,Mbps link.
\emph{Three-party replicated sharing:} For the same semi-honest protocol class, ABY3 compares $2^{10}$ values in 1.3\,ms, SPU's ABY3 in 5\,ms, TF Encrypted's in 6\,ms, and MP-SPDZ's Rep3 in 21\,ms, with 0.11--4.5\,MB of traffic: a 16$\times$ spread in time and 41$\times$ in communication. With local share conversion (\S\ref{sec:e1}), Rep3 matches ABY3 and the spread shrinks to 4.7$\times$. Function-dependent preprocessing (MP-SPDZ's Astra) reaches 1.0\,ms online. Over WAN, all but default Rep3 finish in 0.33--0.41\,s, about four round trips, whereas Rep3 needs 1.17\,s, about 15.
\emph{Shamir sharing:} MPyC's pure-Python implementation is 5$\times$ slower than MP-SPDZ's for comparisons (468 vs.\ 98\,ms) at similar communication.

\para{Accounting changes rankings.} Frameworks place per-operation preprocessing differently: some generate it inside the online computation (Cheetah, SCI, MP-SPDZ), others in a separate phase that published numbers often omit (ABY, CrypTen). Table~\ref{tab:accounting} ranks the secure two-party options for comparisons under both accountings. Counting the separate phase moves CrypTen with an external dealer from first to fourth place on LAN and makes ABY 2.7$\times$ slower. Over WAN, CrypTen's dealer needs 2.6\,s to deliver the triples, twice the online time, so MP-SPDZ's dealer protocol overtakes both. Who generates the correlations matters as much: SPU's SEMI2K beats every secure option only because party~0 acts as the dealer. Gap G1 is thus measurable: without a stated phase and trust accounting, a ranking of frameworks is not well defined.

\begin{table}[t]
\centering
\caption{Accounting changes rankings: secure two-party comparisons ($N=2^{10}$) ranked by online time alone and including per-operation preprocessing that the framework runs as a separate phase. $^\ddagger$Insecure default dealer, not ranked.}
\label{tab:accounting}
\vspace{-3mm}
\scriptsize
\setlength{\tabcolsep}{2.2pt}
\begin{tabular}{@{}l l rrc rrc@{}}
\toprule
& & \multicolumn{3}{c}{\textbf{LAN (ms)}} & \multicolumn{3}{c}{\textbf{WAN (s)}}\\
\cmidrule(lr){3-5}\cmidrule(l){6-8}
\textbf{Framework} & \textbf{Correlations from} & online & +prep & rank & online & +prep & rank\\
\midrule
SPU Cheetah & parties (HE+OT) & 14.8 & 14.8 & 2$\to$1 & 0.832 & 0.832 & 3$\to$3\\
SCI-OT & parties (OT) & 18.8 & 18.8 & 4$\to$3 & 0.539 & 0.539 & 1$\to$1\\
SCI-HE & parties (HE+OT) & 16.3 & 16.3 & 3$\to$2 & 0.619 & 0.619 & 2$\to$2\\
ABY (A+Y) & parties (OT) & 66.3 & 181 & 6$\to$6 & 1.27 & 3.07 & 4$\to$5\\
CrypTen (TTP) & external dealer & 12.4 & 19.8 & 1$\to$4 & 1.33 & 3.94 & 5$\to$6\\
MP-SPDZ Dealer & external dealer & 46.6 & 46.6 & 5$\to$5 & 1.55 & 1.55 & 6$\to$4\\
MP-SPDZ Hemi & parties (HE) & 1041 & 1041 & 7$\to$7 & 9.64 & 9.64 & 7$\to$7\\
MP-SPDZ Semi2k & parties (OT) & 1392 & 1392 & 8$\to$8 & 42.1 & 42.1 & 8$\to$8\\
SPU SEMI2K$^\ddagger$ & party 0 (insecure) & 4.27 & 4.27 & -- & 0.337 & 0.337 & --\\
\bottomrule
\end{tabular}
\vspace{-4mm}
\end{table}

\takeaway[breakable]{Within one protocol class, implementations and their default configurations differ by more than an order of magnitude in time and communication, and across classes the accounting of preprocessing and its trust source reorders the options. Comparisons should fix the protocol class, the phase boundaries, and the source of correlated randomness, and report them.}

\subsection{Workloads and Scaling}
\label{sec:e3}

\begin{table}[t]
\centering
\caption{Workloads (LAN): a $128\times128$ matrix product and ReLU on $2^{14}$ values. Markers as in Table~\ref{tab:bench}.}
\label{tab:e3}
\vspace{-3mm}
\scriptsize
\setlength{\tabcolsep}{3pt}
\begin{tabular}{@{}l rr rr@{}}
\toprule
& \multicolumn{2}{c}{\textbf{matmul $128^2$}} & \multicolumn{2}{c}{\textbf{ReLU $2^{14}$}}\\
\cmidrule(lr){2-3}\cmidrule(l){4-5}
\textbf{Framework (protocol)} & ms & MB & ms & MB\\
\midrule
ABY3 & 2.64 & 0.393 & -- & --\\
MP-SPDZ Rep3 & 3.49 & 0.393 & 353 & 72.9\\
MP-SPDZ Rep3 (local conv.) & 3.44 & 0.393 & 10.9 & 2.28\\
MP-SPDZ Astra (FD, online) & 13.6 & 0.543 & 10.6 & 1.80\\
SPU ABY3 & 28.8 & 0.852 & 27.4 & 2.82\\
TF Encrypted ABY3 & 15.9 & n/r & 43.6 & n/r\\
MP-SPDZ Shamir & 52.3 & 0.786 & 1623 & 234\\
MPyC Shamir & 181 & 1.43 & 8299 & 187\\
MP-SPDZ Rep4 (Mal) & 16.6 & 0.787 & 914 & 162\\
MP-SPDZ PS-Rep (Mal) & 1493 & 245 & 3880 & 391\\
\midrule
CrypTen (TTP) & 11.5 & 0.524 & 59.9 & 7.60\\
SPU SEMI2K$^\ddagger$ & 46.1 & 0.655 & 33.0 & 2.36\\
MP-SPDZ Dealer & 9.54 & 0.655 & 731 & 87.3\\
TF Encrypted Pond & 14.0 & n/r & -- & --\\
\midrule
SPU Cheetah & 449 & 1.81 & 213 & 1.61\\
SCI-OT & 5584 & 1124 & 218 & 18.4\\
SCI-HE & -- & -- & 216 & 18.3\\
MP-SPDZ Semi2k$^\ast$ & 24291 & 4382 & 22336 & 4091\\
MP-SPDZ Hemi$^\ast$ & 105069 & 404 & 16913 & 925\\
\midrule
EMP sh2pc & -- & -- & 270 & 33.6\\
MP-SPDZ SemiBin (GMW)$^\ast$ & -- & -- & 228 & 37.2\\
\bottomrule
\end{tabular}
\vspace{-4mm}
\end{table} 

\para{Matrix products.} Table~\ref{tab:e3} shows that a $128\times128$ product needs less than 1.5\,MB whenever the protocol computes a dot product with a single resharing or opening per output entry. With semi-honest replicated sharing, Rep4, a dealer, or CrypTen's matrix Beaver triples it takes 2.6--46\,ms, and with Shamir sharing 0.05--0.18\,s (MP-SPDZ, MPyC). Protocols that need a triple or an OT batch per \emph{scalar} product pay two to four orders of magnitude more, and application-level work therefore reduces the number of secure multiplications per matrix product~\cite{wang2024trustmis}. SCI-OT needs 5.6\,s and 1.1\,GB, and MP-SPDZ's Semi2k 24\,s and 4.4\,GB including triple generation. HE-based linear algebra depends strongly on packing: Cheetah needs 0.45\,s, but MP-SPDZ's Hemi 105\,s.

\para{ReLU.} The cost of a ReLU is dominated by the comparison. On $2^{14}$ values it ranges from 11\,ms (Astra online, and Rep3 with local share conversion) and 27\,ms (SPU's ABY3) to 0.2--0.3\,s for the dealer-free two-party protocols (Cheetah, SCI, EMP). Dishonest-majority OT/HE-based sharing (MP-SPDZ's Semi2k, Hemi) needs 17--22\,s, a span of over three orders of magnitude for the same function.

\begin{figure}[t]
\centering
\includegraphics[width=\columnwidth]{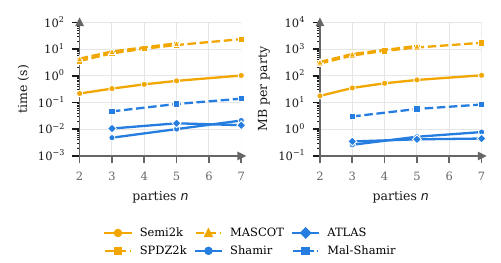}
\vspace{-6mm}
\caption{Party scaling (MP-SPDZ, $2^{14}$ multiplications, LAN). %
}
\label{fig:scaling}
\vspace{-3mm}
\end{figure}

\para{Party scaling.} Figure~\ref{fig:scaling} varies the number of parties $n\in\{2,3,4,5,7\}$. Running time grows from 0.22 to 1.0\,s for Semi2k and from 3.6 to 24\,s for SPDZ$_{2^k}$ between two and seven parties. Between three and seven parties, semi-honest Shamir sharing takes 4.8 to 21\,ms and malicious Shamir 47 to 140\,ms, while ATLAS stays at 11--17\,ms. Dishonest-majority protocols generate preprocessing pairwise, so per-party communication grows linearly in $n-1$ and total communication quadratically: from 18 to 105\,MB per party for Semi2k, and from 290 to 1735\,MB for SPDZ$_{2^k}$. Semi-honest Shamir sharing grows far more slowly (0.26 to 0.79\,MB per party), and malicious Shamir from 3.0 to 8.5\,MB. ATLAS, which was designed for scalability~\cite{goyal2021atlas}, stays almost constant (0.35 to 0.45\,MB). With seven parties, tolerating a dishonest majority costs 170$\times$ in time and 205$\times$ in per-party communication (malicious SPDZ$_{2^k}$ vs.\ malicious Shamir).

\takeaway{Linear algebra is cheap whenever a protocol avoids per-product correlations. Non-linear functions and growing party counts are where dishonest-majority protocols pay the most---by two to three orders of magnitude in our measurements.}

\subsection{What Benchmarking Revealed About the Code}
\label{sec:benchfindings}

Running nine frameworks under one harness surfaced problems that affect results. (i) ABY3's arithmetic-to-binary conversion read an unzeroed buffer and therefore returned wrong results on every conversion after the first; a second defect sent a buffer asynchronously that could be freed before the send completed. Both are fixed in our artifact.
(ii) ABY returned wrong products in 20--40\% of runs when each party was pinned to one core, apparently a race between its OT-extension threads; we ran it with two cores per party.
(iii) SCI's \texttt{hadamard\_product} has undefined behaviour at 64-bit length, and its high-level front end rejects 64-bit rings.
(iv) The pip release of SecretFlow-SPU ships no external dealer for SEMI2K, and its dealer-free option fails at run time, so the only runnable SEMI2K configuration is the insecure default.
None of these issues is visible from the papers. Each would silently change a reported number---or its security---for a user who does not inspect the code.).

However, all parties share one host, so memory bandwidth is shared, and the emulated network omits TCP dynamics. WAN runs longer than 10\,s are single runs, and ABY uses two cores per party. The ops are basic kernels rather than full applications, and some configurations could not be measured at full size (Fig.~\ref{fig:e1}). Our timings therefore characterize protocols and implementations under controlled conditions, not deployments.

\section{From Protocols to Frameworks}
\label{sec:transfer}

We now ask how protocols reach maintained code, and what applications inherit when they build on a framework.

\para{How protocols reach maintained code.} We traced the 43 implementable protocols of Table~\ref{tab:families} into code (dataset in our artifact). Their authors released code for 26 (60\%), but only 7 of these artifacts are still maintained (11 including successor repositories of the same authors), and 7 protocols have no public implementation at all (e.g., Trident, FLASH, Le Mans, and three-halves garbling). Of the 43, 33 (77\%) are available in at least one framework of Table~\ref{tab:frameworks}, and 25 in a maintained one. Two patterns emerge (Table~\ref{tab:upstream} lists examples). First, complete integrations, including malicious variants, are predominantly made by the protocols' own authors: MP-SPDZ's developer co-authored MASCOT, Overdrive, Fantastic Four, and edaBits; EMP-toolkit's lead developer co-authored authenticated garbling and Ferret; and the authors of PICCO and HPMPC integrated their own protocols. Authors were involved in 22 of the 33 integrations, whereas third-party re-implementations usually cover only part of a protocol: ABY3 appears in TF Encrypted and SPU without malicious variants or garbling, SWIFT in SPU is experimental, and FRESCO's SPDZ$_{2^k}$ lacks secure preprocessing. Second, maintained availability rests on one code base: 14 of the 25 protocols reach a maintained framework only through code written by others, 11 of them only through MP-SPDZ, which carries 16 of the 43 protocols. Author maintenance is no guarantee either: EzPC (CrypTFlow2, Orca) and SCALE-MAMBA (TopGear) have had no commit on their default branch since 2024 and 2022, and CrypTen is archived.

\begin{table}[t]
\centering
\caption{Traced integrations of published protocols into frameworks. \textbf{Scope}: \emph{full} = all variants of the paper, including malicious ones where applicable; otherwise the restriction. \textbf{Auth.}: integration by (a team including) the protocol's authors (\cmark) or by others (\xmark). \textbf{Maint.}: framework maintained in November 2026.}
\label{tab:upstream}
\vspace{-3mm}
\scriptsize
\setlength{\tabcolsep}{3pt}
\begin{tabular}{@{}l l l c c@{}}
\toprule
\textbf{Protocol} & \textbf{Framework} & \textbf{Scope} & \textbf{Auth.} & \textbf{Maint.}\\
\midrule
MASCOT~\cite{keller2016mascot} & MP-SPDZ & full & \cmark & \cmark\\
MASCOT~\cite{keller2016mascot} & FRESCO & full & \xmark & \cmark\\
Overdrive~\cite{keller2018overdrive} & MP-SPDZ & full & \cmark & \cmark\\
TopGear~\cite{baum2019topgear} & SCALE-MAMBA & full & \cmark & \xmark\\
Fantastic Four~\cite{dalskov2021fantastic} & MP-SPDZ & full & \cmark & \cmark\\
edaBits~\cite{escudero2020improved} & MP-SPDZ & full & \cmark & \cmark\\
ABY3~\cite{mohassel2018aby3} & ABY3 repository & semi-honest only & \cmark & \cmark\\
ABY3~\cite{mohassel2018aby3} & TF Encrypted, SPU & semi-honest, no garbling & \xmark & \xmark/\cmark\\
SWIFT~\cite{koti2021swift} & SecretFlow-SPU & experimental & \xmark & \cmark\\
ABY2.0~\cite{patra2021aby2} & MOTION2NX & full & \cmark & \xmark\\
Auth.\ garbling~\cite{wang2017authenticated,wang2017global} & EMP-toolkit & full (rewritten 2026) & \cmark & \cmark\\
Ferret~\cite{yang2020ferret} & EMP-toolkit & full & \cmark & \cmark\\
Silent OT~\cite{boyle2019tworound} & libOTe & full & \cmark & \cmark\\
CrypTFlow2~\cite{rathee2020cryptflow2} & EzPC & full & \cmark & \xmark\\
Orca~\cite{jawalkar2024orca} & EzPC & full & \cmark & \xmark\\
FSS for ML~\cite{ryffel2022ariann} & PySyft & removed after v0.2.9 & \cmark & --\\
RSS, $n\le7$~\cite{baccarini2023multi} & PICCO & full & \cmark & \cmark\\
Trio~\cite{harthkitzerow2025trio} & HPMPC & full & \cmark & \cmark\\
\bottomrule
\end{tabular}
\vspace{-4mm}
\end{table}

\para{What applications inherit.} An application built on a framework inherits that framework's trust model and preprocessing assumptions, which are not always restated. For example, MPCFormer~\cite{li2022mpcformer} measures its secure Transformer inference with CrypTen and hence inherits semi-honest security and dealer-generated triples; CrypTFlow2~\cite{rathee2020cryptflow2} builds on EMP's OT and SEAL inside EzPC; and Delphi~\cite{mishra2020delphi} combines SEAL with Swanky's garbling and OT libraries. The security of such an application is bounded by the configuration of the framework it runs on---for instance, whether CrypTen's triples come from party~0 or from an external dealer.
Application papers should therefore report the framework, version, protocol, and preprocessing source they use, exactly as our benchmark does, so that readers can tell which assumptions a claimed result relies on.

\takeaway{Complete integrations come mainly from protocol authors, but maintained availability rests largely on one third-party code base, and 18 of the 43 protocols we systematize are not available in any maintained framework. Absent an incentive or interface for third-party integration, the community repeatedly re-implements baselines, and applications inherit assumptions (dealers, semi-honest security) that their papers may not state.}

\section{Open Problems}
\label{sec:open}

We list the problems we consider most urgent, ordered by how directly they block the transfer of MPC research into practice. For each we state why it remains open.

\para{Dealer-free preprocessing for the fastest online phases.} The cheapest online phases (FSS-based comparisons, function-dependent masking) obtain their correlations from a trusted dealer or require circuit-specific preprocessing (\S\ref{sec:da}, \S\ref{sec:fdp}). Generating FSS keys for comparisons on 32--64-bit inputs without a dealer, and with malicious security, remains far more expensive than dealer-based generation. PCG-based approaches~\cite{boyle2019efficient,rachuri2022lemans} reduce the communication for Beaver- and VOLE-type correlations but do not yet cover FSS correlations. \emph{Open question:} can comparison/ReLU correlations be produced by the computing parties at a cost within a small factor of generating Beaver triples?

\para{Standardized, verifiable benchmarking.} Section~\ref{sec:benchmark} required per-framework instrumentation because frameworks generate preprocessing before, inside, or interleaved with their online phase, so published numbers cannot be compared without inspecting each framework. No benchmark suite fixes phase boundaries (setup, offline, input, online, output), security configuration, and network model across frameworks. \emph{Open question:} a framework-agnostic harness that fixes phase boundaries and network conditions and records the security configuration, similar in spirit to the reproducible containers of Hastings et al.~\cite{hastings2019sok} but for performance; our emulator and drivers are a first step.

\para{Assurance that code implements the claimed protocol.} We found discrepancies between claimed and implemented guarantees (\S\ref{sec:frameworks}), and differential testing has uncovered bugs that silently corrupt results in ML-oriented frameworks~\cite{pang2024mpcdiff}. Formal verification of MPC protocols rarely reaches optimized implementations. \emph{Open question:} machine-checkable security metadata for frameworks (adversary, threshold, preprocessing source) plus testing or verification techniques that detect deviations from the specified protocol, including malicious-security checks that are present in the paper but absent in the code.

\para{Upstreaming protocols into maintained frameworks.} Protocols reach maintained frameworks mainly through their authors (\S\ref{sec:transfer}), since integration means adapting a protocol to a framework's sharing representation, preprocessing interface, and compiler. \emph{Open question:} protocol-agnostic intermediate representations and preprocessing interfaces that make a new multiplication or comparison protocol a drop-in module rather than a fork.

\para{Many-party dishonest-majority computation.} Most frameworks and protocols we surveyed target two to four parties. SPDZ-family preprocessing scales quadratically in $n$, and garbled tables in BMR grow with $n$ (\S\ref{sec:dm}, \S\ref{sec:gc}). PCG-based and fluid protocols~\cite{rachuri2022lemans} and packed secret sharing with constant online communication per gate~\cite{escudero2022turbopack,escudero2023superpack} point to a solution, but none is available in a maintained framework. \emph{Open question:} malicious dishonest-majority protocols whose per-party cost is independent of $n$, implemented and evaluated with tens of parties.

\para{Numerical correctness in rings.} Fixed-point arithmetic over $\Zl$ relies on (probabilistic) truncation, which introduces small errors and, with small probability, large errors. These propagate through deep computations, and their effect on accuracy is rarely quantified~\cite{pang2024mpcdiff}. \emph{Open question:} truncation and parameter-selection methods with provable error bounds at low overhead, exposed by frameworks as explicit, checkable parameters rather than hidden defaults.

\section{Conclusion}
\label{sec:conclusion}

We systematized the bridge between MPC protocols and open-source frameworks. The trust model precedes every performance consideration, and preprocessing is where both efficiency and hidden trust reside. Validating 33 frameworks against their code reveals gaps between claimed and implemented guarantees and a widespread, often implicit, reliance on trusted dealers. Our benchmark separates protocol from implementation effects, shows that the accounting of preprocessing reorders the options, and exposed defects that silently change results. Protocols reach maintained frameworks mostly through their authors, which makes upstreaming and standardized benchmarking the most pressing community problems.

\bibliographystyle{ACM-Reference-Format}
\bibliography{mybib}

% \clearpage
\appendix

\section{Open Science}
\label{app:openscience}

Our artifact at \url{https://anonymous.4open.science/r/MPC-SOK-0F46/} contains (i) the user-space network emulator, the benchmark harness, and the per-framework drivers, build scripts, and patches for all frameworks in Tables~\ref{tab:bench} and~\ref{tab:benchconfig} (exact versions/commits and compiler flags); (ii) the raw measurement logs (JSON lines for every run) and network calibration logs; (iii) the framework dataset underlying Tables~\ref{tab:frameworks} and~\ref{tab:repo}: for each framework its repository, the inspected snapshot, the GitHub metadata, its categorical attributes, and the validation notes and code evidence behind every gap note; and (iv) the protocol-to-code dataset of \S\ref{sec:transfer}. All artifacts will remain accessible throughout the review process.

\section{MP-SPDZ Protocols and Full Results in \S\ref{sec:e1}}
\label{app:e1full}

MP-SPDZ's protocol names denote: Rep3, semi-honest three-party replicated sharing~\cite{araki2016high}, compiled by default or with local share conversion~\cite{mohassel2018aby3}; PS-Rep and Mal-Shamir, malicious replicated and Shamir sharing with triple sacrifice, where PS-Rep verifies products after the fact~\cite{lindell2017framework,eerikson2020use}; SY-Rep, replicated sharing with SPDZ-style MACs; Rep4, Fantastic Four~\cite{dalskov2021fantastic}; Semi2k and SemiBin, semi-honest OT-based additive and Boolean sharing; Hemi, semi-honest triples from semi-homomorphic encryption~\cite{keller2018overdrive}; LowGear and its covert variant CowGear~\cite{keller2018overdrive}; Tinier, TinyOT-style Boolean sharing~\cite{frederiksen2015tinier}; and Semi-/Mal-BMR, BMR with semi-honest or MASCOT-based garbling~\cite{lindell2015efficient}. All builds used gcc~9.4 on Ubuntu~20.04 unless stated; MP-SPDZ used its official 0.4.4 release binaries. Table~\ref{tab:e1full} gives the complete E1 measurements of Figure~\ref{fig:e1}, including communication and rounds.

\begin{table}[t]
\centering
\caption{Full results of \S\ref{sec:e1} (MP-SPDZ 0.4.4, $N=2^{10}$; $^{\S}N=64$). LAN time in ms, WAN time in s, communication in MB summed over parties (LAN). Dishonest-majority protocols include on-demand preprocessing; Astra/Trio report the online phase (their offline phase adds 0.054\,MB for \texttt{mult} and 0.086\,MB for \texttt{cmp}). ``--'': not measured (WAN runs of configurations with more than 15\,GB of LAN traffic).}
\label{tab:e1full}
\vspace{-3mm}
\scriptsize
\setlength{\tabcolsep}{2.3pt}
\begin{tabular}{@{}l l c c rrrr rrrr@{}}
\toprule
& & & & \multicolumn{4}{c}{\texttt{mult}} & \multicolumn{4}{c}{\texttt{cmp}}\\
\cmidrule(lr){5-8}\cmidrule(l){9-12}
\textbf{Fam.} & \textbf{Protocol} & \textbf{Adv.} & \textbf{$n$} & LAN & WAN & MB & rnd & LAN & WAN & MB & rnd\\
\midrule
HM1 & Shamir & SH & 3 & 0.587 & 0.0867 & 0.0492 & 1 & 97.6 & 2.38 & 14.7 & 30\\
HM1 & ATLAS & SH & 3 & 1.13 & 0.289 & 0.0658 & 6 & 149 & 5.49 & 18.6 & 99\\
HM1 & Mal-Shamir & Mal & 3 & 3.62 & 0.446 & 0.566 & 9 & 548 & 14.7 & 108 & 176\\
\midrule
HM2 & Rep3 & SH & 3 & 0.281 & 0.0833 & 0.0246 & 1 & 21.4 & 1.17 & 4.53 & 22\\
HM2 & Rep3 (local conv.) & SH & 3 & 0.305 & 0.0833 & 0.0246 & 1 & 1.33 & 0.410 & 0.118 & 10\\
HM2 & PS-Rep & Mal & 3 & 1.29 & 0.332 & 0.120 & 7 & 251 & 5.32 & 24.3 & 87\\
HM2 & SY-Rep & Mal & 3 & 2.28 & 1.05 & 0.113 & 25 & 181 & 18.1 & 22.0 & 410\\
HM2-FD & Astra & SH & 3 & 0.249 & 0.0817 & 0.0484 & 2 & 0.994 & 0.328 & 0.111 & 16\\
HM2-FD & Trio & SH & 3 & 0.248 & 0.0817 & 0.0484 & 2 & 1.13 & 0.329 & 0.111 & 16\\
\midrule
HM3 & Rep4 & Mal & 4 & 0.720 & 0.203 & 0.0493 & 2 & 57.1 & 1.99 & 10.1 & 33\\
\midrule
DM1 & Semi2k & SH & 2 & 15.9 & 0.623 & 2.15 & 14 & 1392 & 42.1 & 256 & 634\\
DM1 & Hemi & SH & 2 & 89.2 & 0.540 & 3.21 & 4 & 1041 & 9.64 & 57.7 & 49\\
DM1 & SPDZ$_{2^k}$ & Mal & 2 & 229 & 6.02 & 35.1 & 65 & 46720 & 1079 & 6833 & 9013\\
DM1 & MASCOT & Mal & 2 & 314 & 5.89 & 40.0 & 49 & 61728 & 1106 & 9015 & 5081\\
DM1 & LowGear & Mal & 2 & 6315 & 57.7 & 220 & 775 & 16574 & 195 & 676 & 2763\\
DM1 & CowGear & Cov & 2 & 5406 & 58.3 & 220 & 775 & 16739 & 196 & 676 & 2763\\
\midrule
DM2 & SemiBin (GMW) & SH & 2 & 278 & 10.0 & 41.5 & -- & 25.4 & 1.30 & 3.16 & --\\
DM2 & Tinier & Mal & 2 & 93686 & 5704 & 12586 & -- & 2829 & 169 & 371 & --\\
\midrule
GC2 & Yao & SH & 2 & 1327 & 28.7 & 141 & -- & 41.5 & 1.21 & 4.10 & --\\
\midrule
GCn & Semi-BMR$^{\S}$ & SH & 3 & 207394 & -- & 66934 & -- & 5338 & 132 & 1976 & --\\
GCn & Mal-BMR$^{\S}$ & Mal & 3 & -- & -- & -- & -- & 53882 & 1242 & 13710 & --\\
\midrule
DA & Dealer & SH & 3 & 0.574 & 0.0882 & 0.0410 & 3 & 46.6 & 1.55 & 5.48 & 26\\
\bottomrule
\end{tabular}
\vspace{-3mm}
\end{table}

\section{Ethical Considerations}
This work analyses publicly available source code, documentation, and publications, and benchmarks software on our own machines. It involves no human subjects, personal data, or interaction with deployed systems. Where we observed discrepancies between documented and implemented security guarantees, we report them to help users avoid misconfiguration; none constitutes an exploitable vulnerability in a deployed service. %

\end{document}